\documentclass[aps,prx,twocolumn,notitlepage,superscriptaddress]{revtex4-2}
\usepackage{amsmath,amssymb}
\usepackage{bm}
\usepackage{natbib}
\usepackage{mathtools}
\usepackage{braket}
\usepackage[hidelinks,colorlinks=false]{hyperref}
\usepackage{graphicx}
\usepackage[dvipsnames]{xcolor}
\usepackage{color}
\usepackage[caption=false]{subfig}
\usepackage{blkarray}
\usepackage{hhline}
\DeclareMathOperator{\Tr}{Tr}

\begin{document}

\title{Unified Picture of Gate Errors from Qubit–Defect Interactions}

\author{Moein Malekakhlagh}
\email{moein.malekakhlagh@ibm.com}
\affiliation{IBM Quantum, Thomas J. Watson Research Center, 1101 Kitchawan Rd, Yorktown Heights, NY, 10598, USA}

\author{Jerry Tersoff}
\email{tersoff@us.ibm.com}
\affiliation{IBM Quantum, Thomas J. Watson Research Center, 1101 Kitchawan Rd, Yorktown Heights, NY, 10598, USA}

\begin{abstract}
We present a comprehensive quantitative analysis of the impact of parasitic two-level-system (TLS) defects on gate performance in superconducting quantum computers. Using time-dependent perturbation theory we show that qubit-TLS coupling causes a dominant swap error accompanied by a phase-shift error that is much less significant. A major result of this work is a universal model for gate error: the ``error cross section'', defined as the TLS-induced error integrated over TLS-qubit detuning, is $\sim\pi g_{qt}^2 \tau_g$, depending only on the qubit-TLS coupling strength $g_{qt}$ and gate time $\tau_g$. Although the error profile as a function of detuning depends strongly on the details of the gate control, the error scales simply as $g_{qt}^2$ with coupling strength, and the integrated error remains approximately invariant across gate-control protocols. We perform extensive numerical simulations of representative single-qubit and two-qubit gates, finding excellent agreement with the model prediction. TLSs on the two-qubit coupler cause much weaker errors, but they also obey the $g_{qt}^2$ scaling.  
\end{abstract}

\maketitle

\textbf{\textit{Introduction}}---The performance of superconducting quantum computers is currently limited by parasitic two-level-system (TLS) defects \cite{martinis2005decoherence, barends2013coherent, lisenfeld2016decoherence, klimov2018fluctuations, mohseni2024build, van2024advanced}, a seemingly universal feature of amorphous insulators \cite{phillips1987tls, mueller2019towards}. TLSs have been studied extensively, first as a puzzle in low-temperature physics \cite{phillips1987tls}, and more recently because of their importance in quantum computing \cite{martinis2005decoherence, barends2013coherent, lisenfeld2023enhancing, klimov2024optimizing, kim2025error}. In particular, the effect of TLSs on the coherence of superconducting qubits is well understood theoretically \cite{martinis2005decoherence, barends2013coherent, faoro2015interacting, matityahu2016decoherence, matityahu2024qubit}, and many experiments have explored their characteristics in quantum hardware \cite{simmonds2004decoherence, martinis2005decoherence, barends2013coherent, lisenfeld2016decoherence, klimov2018fluctuations, lisenfeld2019electric, carroll2022dynamics}.

Gate fidelity \cite{nielsen2002simple, pedersen2007fidelity, magesan2011scalable, magesan2012efficient} is a key metric of quantum computer performance. Despite recent advances \cite{abad2022universal, agarwal2024modelling, cho2023simulating}, the influence of TLS defects on gate operations remains only partially understood. While a TLS that limits qubit coherence is expected to reduce gate fidelity, the observed correlation between coherence and fidelity is weak and indirect \cite{mohseni2024build}.

In this work, we present a comprehensive analysis of TLS-induced errors in superconducting single- and two-qubit gates. Starting from a simplified analytic model, we show that the dominant contribution is an excitation swap between the qubit and the TLS, with only a small phase shift. We derive a remarkably simple and nearly universal description of TLS-induced gate errors and validate these predictions through simulations of representative state-of-the-art single-qubit \cite{motzoi2009simple,chow2010optimized,lucero2010reduced,chen2016measuring,gambetta2011analytic,mckay2017efficient} and two-qubit gates \cite{yan2018tunable, collodo2020implementation, xu2020high, li2020tunable, stehlik2021tunable, chu2021coupler, goto2022double, li2024realization}.

TLS frequencies exhibit fluctuations, often described as spectral diffusion \cite{klimov2018fluctuations, carroll2022dynamics}, leading to large variations in their impact as they move in and out of resonance with the qubit. If the frequencies are unknown during the experiment, the natural measure of a TLS’s impact is the integral of TLS-induced error over the TLS frequency. We call this the error cross section $\sigma_{\text{t}}$, in analogy to a scattering cross section \cite{peskin2018introduction, griffiths2020introduction}. We find that a TLS with coupling strength $g_{qt}$ to a qubit yields a nearly \textit{universal} error cross section $\sigma_{\text{t}} \sim \pi g_{qt}^2 \tau_g$, where $\tau_g$ is the gate time. In other words, the TLS-induced qubit error redistributes over the TLS-qubit detuning in such a way that $\sigma_{\text{t}}$ remains nearly invariant. This behavior holds remarkably well in our simulations of microwave-driven single-qubit gates, and flux-activated two-qubit gates implemented via a tunable coupler. Moreover, when multiple TLSs interact with the gate, we show that their error contributions are linearly additive.  From these results we derive a simple expression giving the gate error directly in terms of the TLS density.

This simplified picture applies because gates typically operate in the regime of error $\ll 1$. Even when a gate becomes unusable due to a strong TLS, the corresponding error rarely exceeds a few percent. The TLS can therefore be treated as a weak perturbation.  Formally, this is done as a series expansion in $g_{qt}\tau_g$, where $g_{qt}\tau_g \ll 1$ ensures negligible excitation return from the TLS back to the qubit. Our full simulations confirm the validity of such a treatment. 

Moreover, gate times of 30--70 ns on current hardware are much shorter than typical TLS coherence times \cite{lisenfeld2016decoherence}, allowing for a coherent description of the interaction. For completeness, we show that our central result remains valid even in the presence of very strong TLS decoherence, where decoherence causes spectral broadening while leaving the error cross section unchanged (see SM).

For two-qubit gates, an intermediate coupler must also be considered. Although it nominally starts each gate in the ground state and is thus insensitive to direct TLS swaps, it hybridizes with the qubits during operation. As a result, a TLS on the coupler can induce errors through indirect coupling, producing error cross sections roughly an order of magnitude smaller than those from qubit TLSs. Coupler TLSs are particularly problematic because they remain largely undetectable in standard $T_1$ measurements, where qubit–coupler hybridization is minimal. This is one factor contributing to the poor correlation between $T_1$ and gate fidelity.

More importantly, $T_1$ reflects TLSs near the qubit’s idle frequency, with the range of impact controlled by the TLS coherence time.  In contrast, our simulations show that single-qubit gates are affected by TLSs over a much wider range of detuning, primarily controlled by the gate time.  For two-qubit gates the qubit sweeps through an even larger range.  This has important implications for TLS mitigation, which is achieved by moving the TLS \cite{lisenfeld2019electric, lisenfeld2023enhancing, kim2025error} or qubit \cite{klimov2024optimizing}.  The impact of a TLS on $T_1$ can often be dramatically decreased by shifting the relative frequency by less than 10 MHz. We find that avoiding the TLS impact on a gate requires a much larger tuning range of 50--100 MHz. This also increases the risk of running into another TLS.

\textbf{\textit{Universal TLS error model}}---To motivate the universal error model, we first examine a TLS interacting with a single qubit, as part of a larger gate architecture. In a simplified treatment that ignores other degrees of freedom, the dynamics in the single-excitation subspace is described by the Hamiltonian 
\begin{align}
\hat{H}_{1e}(t)  = \begin{bmatrix}
0  & g_{qt} \\
g_{qt} & \Delta_{tq}(t)
\end{bmatrix} \;,
\label{eq:UnivTLSmodel-Def of H_1e}
\end{align}
where $g_{qt}$ is the coupling strength, and $\Delta_{tq}(t) \equiv \Delta_{tq} + \delta_{tq}(t)$ is the time-dependent TLS-qubit detuning with initial static $\Delta_{tq}$ and generic control $\delta_{tq}(t)$ components. In the regime where $\delta_{tq}(t)$ sweeps the qubit through resonance with the TLS, the resulting swap is called Landau-Zener (LZ) tunneling \cite{zener1932non, vitanov1999transition, wittig2005landau, martinis2014fast}.

The corresponding time evolution operator $\hat{U}_{1e}(\tau_g, 0)\equiv \mathcal{T}\exp[-i\int_{0}^{\tau_g}dt'\hat{H}_{1e}(t')]$, over an operation time $\tau_g$, cannot be solved exactly, and therefore we treat it using time-dependent perturbation \cite{magnus1954exponential, blanes2009magnus, blanes2010pedagogical, puzzuoli2023algorithms}. The qubit's excited state undergoes both a population decay $p_{q\leftrightarrow t}$ and a phase shift $\alpha_q$, which we write as $\ket{1_q}\rightarrow \sqrt{1-p_{q\leftrightarrow t}}e^{i\alpha_q}\ket{1_q}$. The lowest-order expression for the population decay, when expanded further in powers of $g_{qt}\tau_g$, reads  [see the Supplementary Material (SM)]
\begin{align}
p_{q\leftrightarrow t} = \left|\int_{0}^{\tau_g} dt' g_{qt}e^{-i [\Delta_{tq}t'+\phi_{tq}(t')]}\right|^2 + O(g_{qt}^4\tau_g^4) \;,
\label{eq:UnivTLSmodel-trans prob}
\end{align}
where $\phi_{tq}(t') \equiv \int_{0}^{t'} dt''\delta_{tq}(t'')$ denotes the accumulated dynamical phase induced by the pulse. Furthermore, under a slowly varying detuning approximation, we find the lowest-order phase shift $\alpha_q \approx g_{qt}^2 \int_{0}^{\tau_g} dt' \int_{0}^{\tau_g-t'} ds \sin [\Delta_{tq}(t')s] + O(g_{qt}^4\tau_g^4)$ (see SM for the full expression). 

%%%%%%%%%%%%% Fig: X gate sim %%%%%%%%%%%%%%%%%%%%%%%%%%%%%%%%%%%%%%%%%%%
\begin{figure}[t!]
\centering
\includegraphics[height=0.135\textheight]{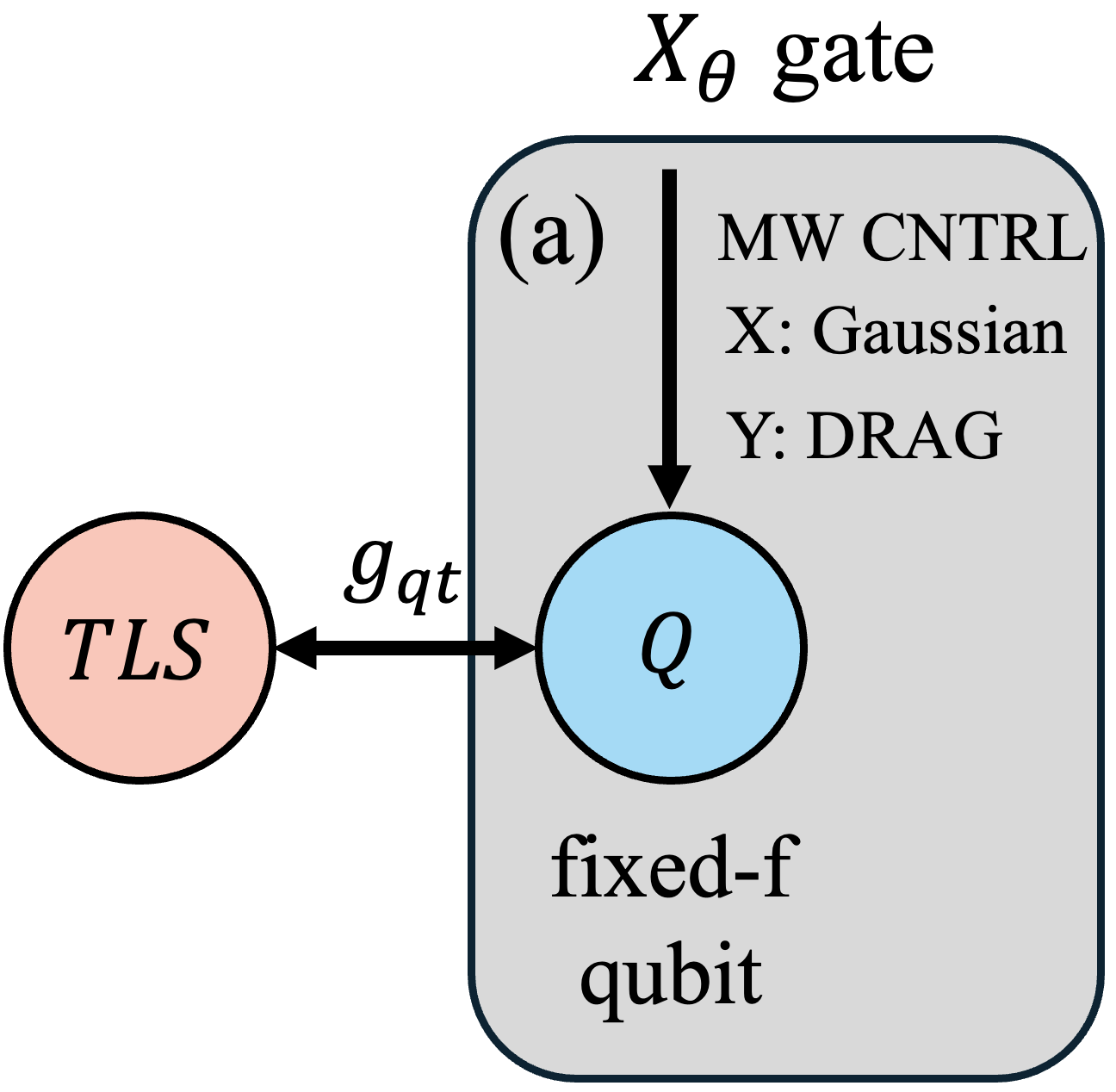}
\includegraphics[height=0.125\textheight]{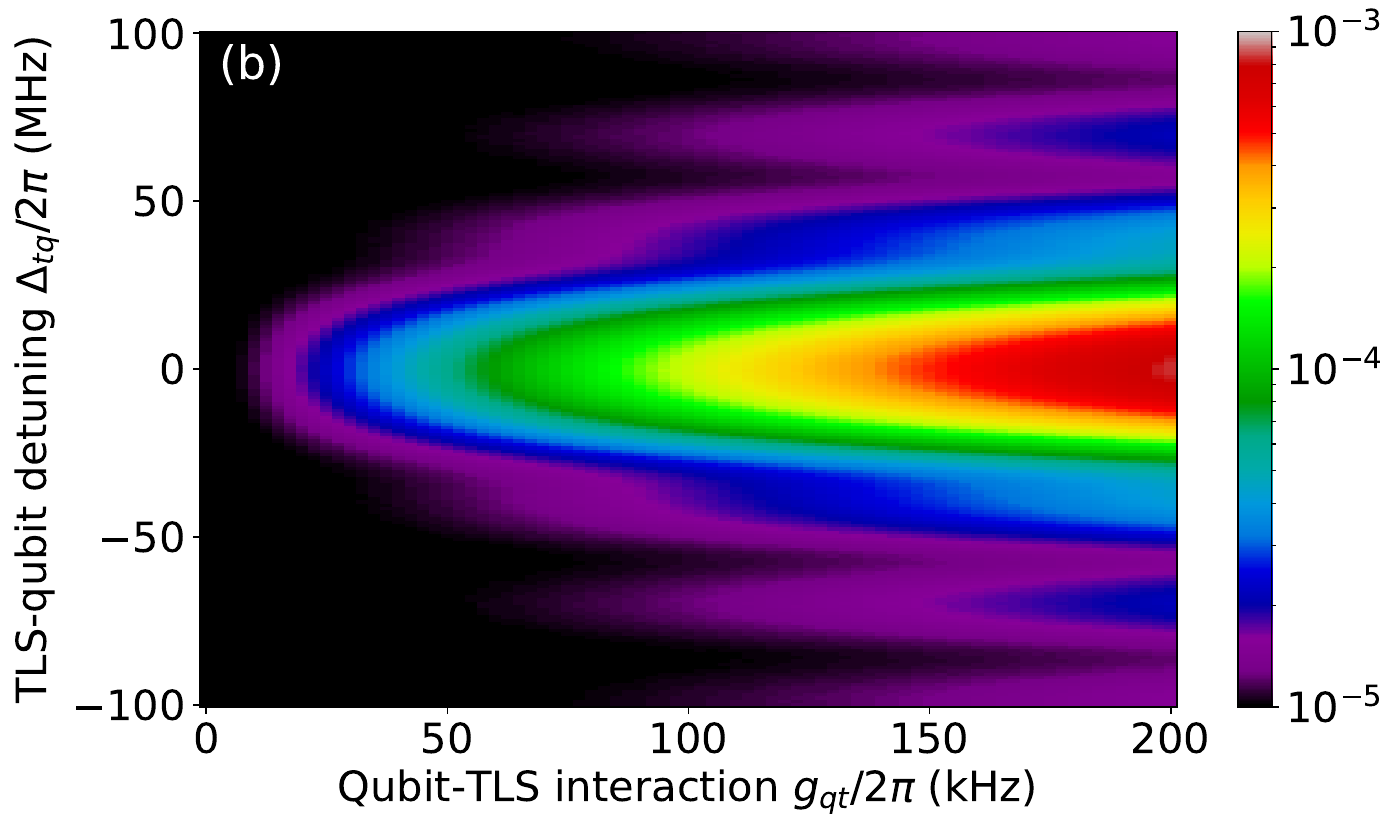}
\includegraphics[scale=0.32]{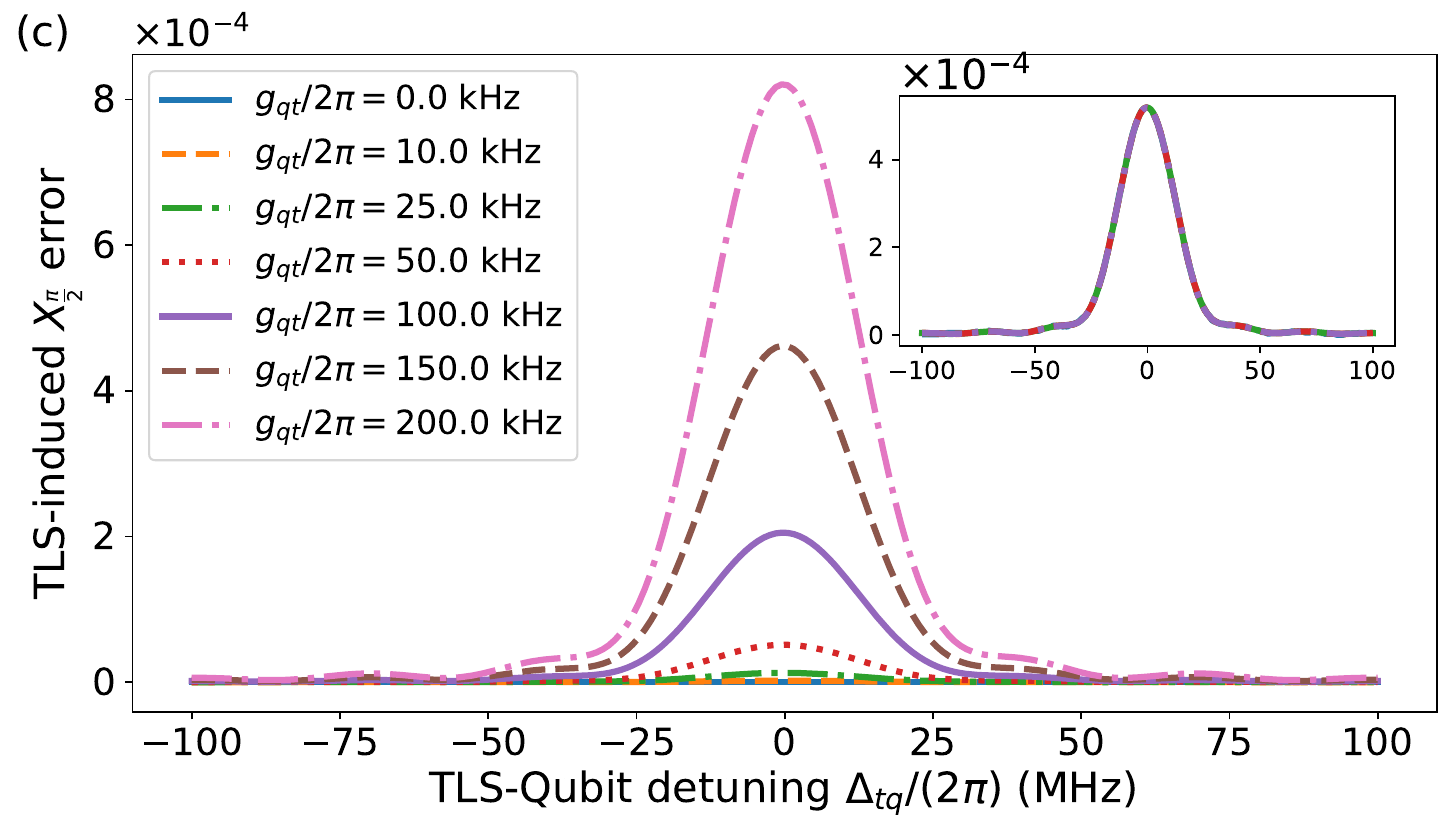}
\includegraphics[scale=0.32]{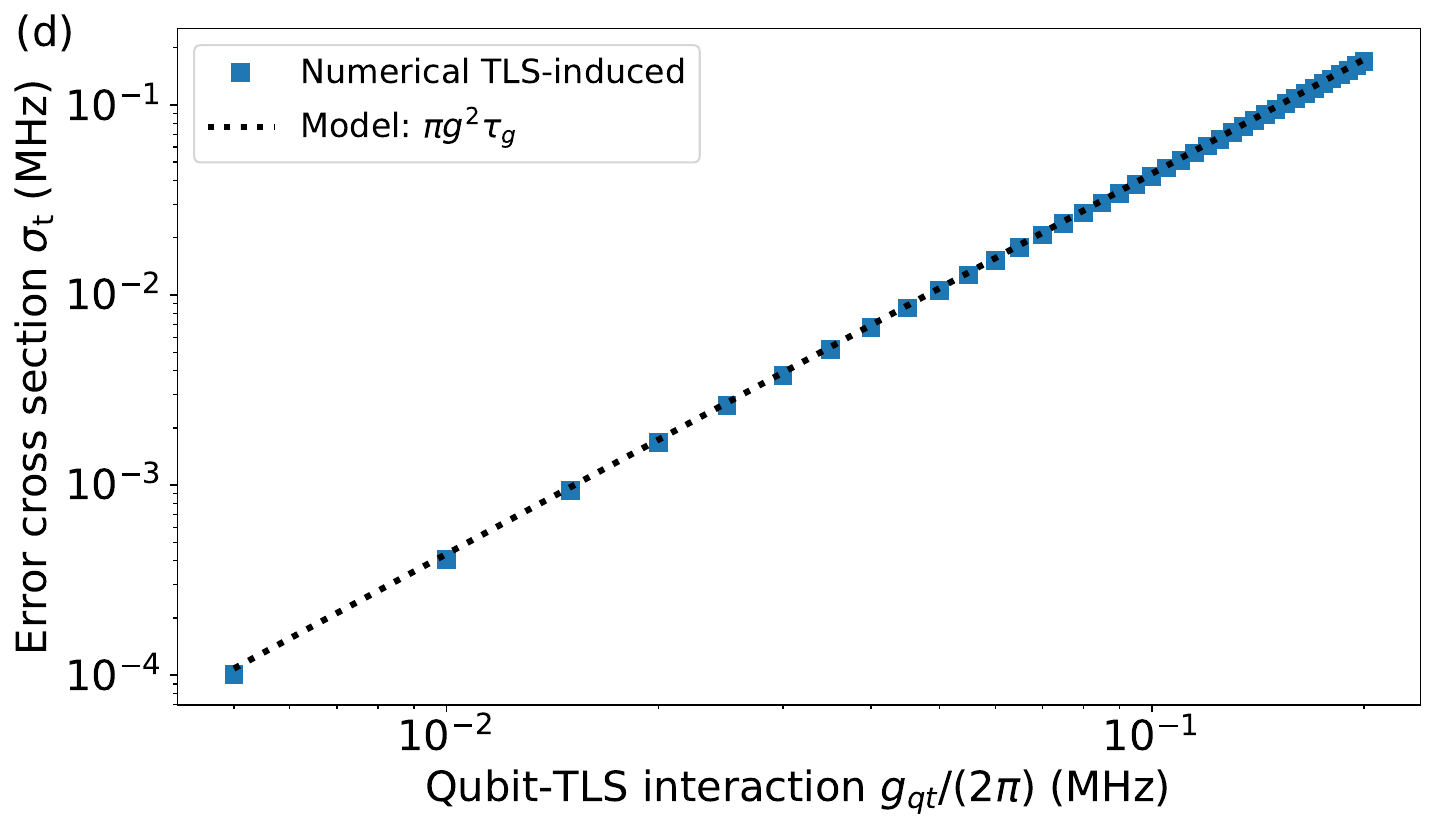}
\caption{Numerical simulation of TLS-induced error on a single-qubit $X_{\pi/2}$ gate: (a) Schematic of the single-qubit gate setup, where a weakly anharmonic data qubit $Q$ is coupled to a parasitic TLS. The gate is driven by a microwave pulse with a Gaussian envelope and a DRAG correction. (b) $X_{\pi/2}$ gate error versus qubit–TLS coupling $g_{qt}/2\pi \in [0, 200]$ kHz and detuning $\Delta_{tq}/2\pi\in [-100, 100]$ MHz, optimized over the main pulse and DRAG amplitudes for a gate duration of $\tau_g = 35$ ns. Qubit anharmonicity is set to -240 MHz. (c) After subtracting the baseline intrinsic gate error, the TLS-induced contribution displays the expected $g_{qt}^2$ scaling. In the inset, each curve is divided by $g_{qt}^2$ confirming this behavior. (d) Comparison of the integrated error from (c) with the universal TLS error model~(\ref{eq:UnivTLSmodel-universality}) as a function of coupling, showing excellent agreement.}
\label{fig:numerical_tls_x_sim}
\end{figure}
%%%%%%%%%%%%%%%%%%%%%%%%%%%%%%%%%%%%%%%%%%%%%%%%%%%%%%%%%%%%%%%%%%%%%%%%%%

We next evaluate the TLS-induced gate error averaged over the qubit subspace \cite{pedersen2007fidelity}. We initialize the TLS in its ground state and compute the fidelity (1-error) by projection of the final evolution onto that state. Thus qubit-to-TLS excitation transfer counts as loss. For weak couplings, we obtain (see SM)
\begin{align}
\begin{split}
E_{\text{t}} =  \frac{p_{q \leftrightarrow t}}{2} + \frac{p_{q \leftrightarrow t}^2}{24} + \frac{\alpha_q^2}{6} +  O(g_{qt}^6\tau_g^6) \;.
\label{eq:UnivTLSModel-F_avg Sol}
\end{split}
\end{align}
Thus the decay contribution, $E_{\text{t}}^{\text{decay}} = p_{q\leftrightarrow t}/2 + p_{q\leftrightarrow t}^{\,2}/24$,
starts at second order in $g_{qt}\tau_g$, while the coherent phase contribution, $E_{\text{t}}^{\text{dephase}} = \alpha_q^2/6$, first enters at fourth order. Integrating the TLS-induced error over the TLS-qubit detuning gives an approximately universal error cross section (see SM for derivation):
\begin{align}
\sigma_{\text{t}}\equiv \int_{-\infty}^{\infty} d \Delta_{tq}E_{\text{t}} \approx \pi g_{qt}^2 \tau_g  \;.
\label{eq:UnivTLSmodel-universality}
\end{align}
The error cross section is therefore invariant under arbitrary detuning control depending only on coupling $g_{qt}$ and gate time $\tau_g$. 

For applications such as randomized benchmarking (RB) \cite{magesan2011scalable, magesan2012efficient}, we must trace over the unobserved TLS states. This reduced-channel error preserves the leading-order invariance, with cross sections $2\pi g_{qt}^2\tau_g/3$ for single-qubit gates and $4\pi g_{qt}^2\tau_g/5$ for two-qubit gates (see SM). TLS memory between Cliffords is expected to contribute only higher-order corrections under Clifford randomization.

A few remarks regarding the assumptions and regime of validity are warranted. First, we expect the model to hold for sufficiently weak coupling and short times, where $g_{qt}\tau_g \ll 1$, such that higher-order terms of $O(g_{qt}^4\tau_g^4)$ in the decay probability are negligible. Second, beyond decay, the TLS induces a phase shift of the qubit state which scales as $g_{qt}^2\tau_g^2$, but the resulting phase error enters only at $O(g_{qt}^4\tau_g^4)$. Consequently, deviations from the universal error model become appreciable only at a rather strong $g_{qt}$, where the gate is inoperable; a conclusion confirmed by our numerical gate simulations. Third, notably, the observed numerical deviations saturate, suggesting that our universal expression sets an upper bound on the error cross section. Fourth, the universal error model~(\ref{eq:UnivTLSmodel-universality}) is formally derived for an isolated qubit–TLS system, and corrections are observed when strong hybridization with the coupler is taken into account.

\textbf{\textit{TLS on single-qubit gates}}---We next study TLS-induced errors in single-qubit operations and compare with the universal error model. We numerically simulate realistic microwave-driven $X_{\theta}$ gates on a weakly anharmonic qubit coupled to a TLS (Fig.~\ref{fig:numerical_tls_x_sim}(a)). The gate is realized here using a truncated Gaussian envelope along the $X$ quadrature, complemented by a DRAG correction on the $Y$ quadrature \cite{motzoi2009simple, gambetta2011analytic} to selectively improve leakage and phase errors. In the frame rotating with the qubit frequency, the Hamiltonian is obtained as
\begin{align}
\begin{split}
\hat{H}_{s}(t) & = \frac{a_q}{2}\hat{q}^{\dag}\hat{q}^{\dag}\hat{q}\hat{q} + \Delta_{tq} \hat{s}_t^{+} \hat{s}_t^{-} + g_{qt} (\hat{q} \hat{s}_t^{+} + \hat{q}^{\dag} \hat{s}_t^{-}) \\
& + \frac{\Omega_x(t)}{2}(\hat{q}+\hat{q}^{\dag}) -i\frac{\Omega_y(t)}{2}(\hat{q}-\hat{q}^{\dag}) \;,
\end{split}
\label{eq:TLSXtheta-Def of Hrf}
\end{align}
where $a_q$, $\Delta_{tq}$ and $g_{qt}$ are the qubit anharmonicity, TLS-qubit detuning, and coupling, respectively, and $\Omega_x(t)$ and $\Omega_y(t)$ denote the microwave drive envelopes along X and Y quadratures. We perform numerical simulations, using Qiskit Dynamics \cite{puzzuoli2023qiskit}, and evaluate the gate error \cite{pedersen2007fidelity} with and without the TLS; their difference defines the TLS-induced gate error. The average is taken over the initial computational qubit states (see SM for model and simulation details).   

Figure~\ref{fig:numerical_tls_x_sim} summarizes the simulation setup and the resulting TLS-induced gate errors. Panel (b) shows the error of the $X_{\pi/2}$ gate as a function of qubit-TLS coupling $g_{qt}$ and the TLS-qubit detuning $\Delta_{tq}/2\pi$ for fixed qubit frequency of $\omega_{q}/2\pi = 5$ GHz. The main and DRAG pulse amplitudes are optimized for a $\tau_g = 35$ ns gate in the absence of a TLS. We observe a nearly symmetric error peak with respect to detuning, suggesting that the gate induces only a small qubit Stark shift. After subtracting the baseline intrinsic (non-TLS) errors, panel (c) shows a clear $g_{qt}^2$ scaling of the TLS-induced errors, in agreement with leading-order perturbation theory. Furthermore, panel (d) shows excellent agreement with the universal error model~(\ref{eq:UnivTLSmodel-universality}), obtained through a numerical integration of the TLS-induced errors over the detuning.  

%%%%%%%%%%%%% Fig: CPhase gate sim %%%%%%%%%%%%%%%%%%%%%%%%%%%%%%%%%%%%%%%%%%%
\begin{figure}[t!]
\centering
\includegraphics[scale=0.089]{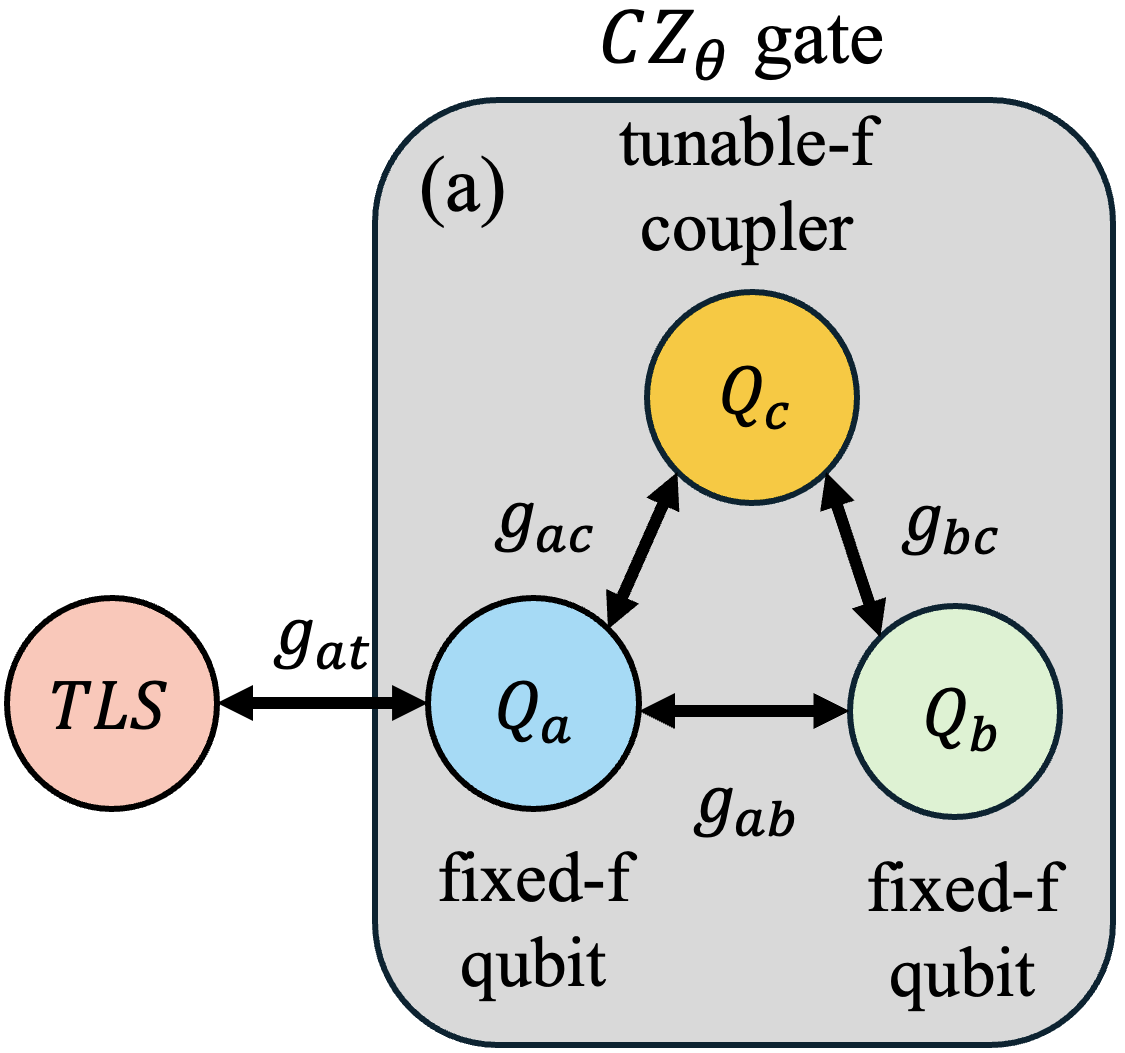}
\includegraphics[scale=0.21]{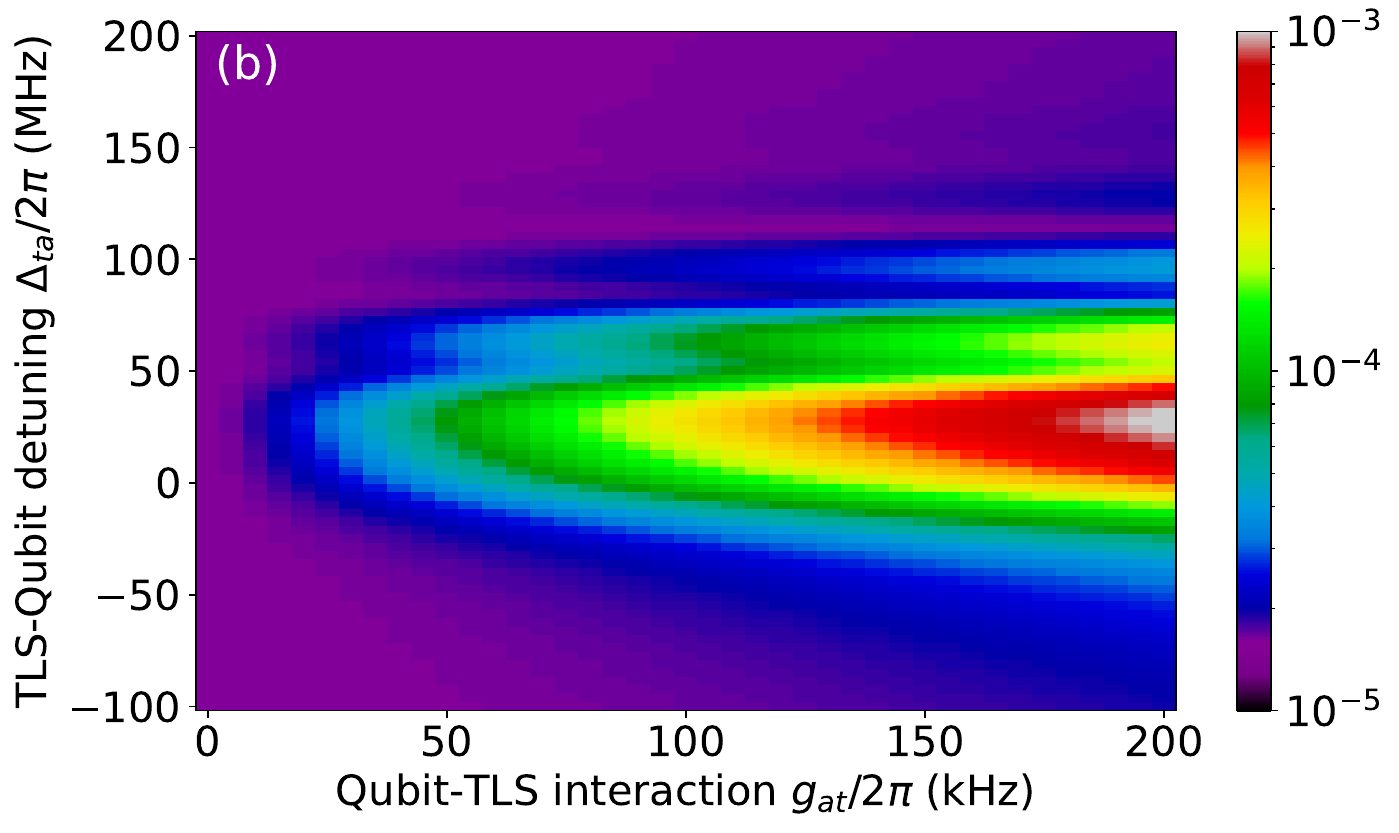}
\includegraphics[scale=0.32]{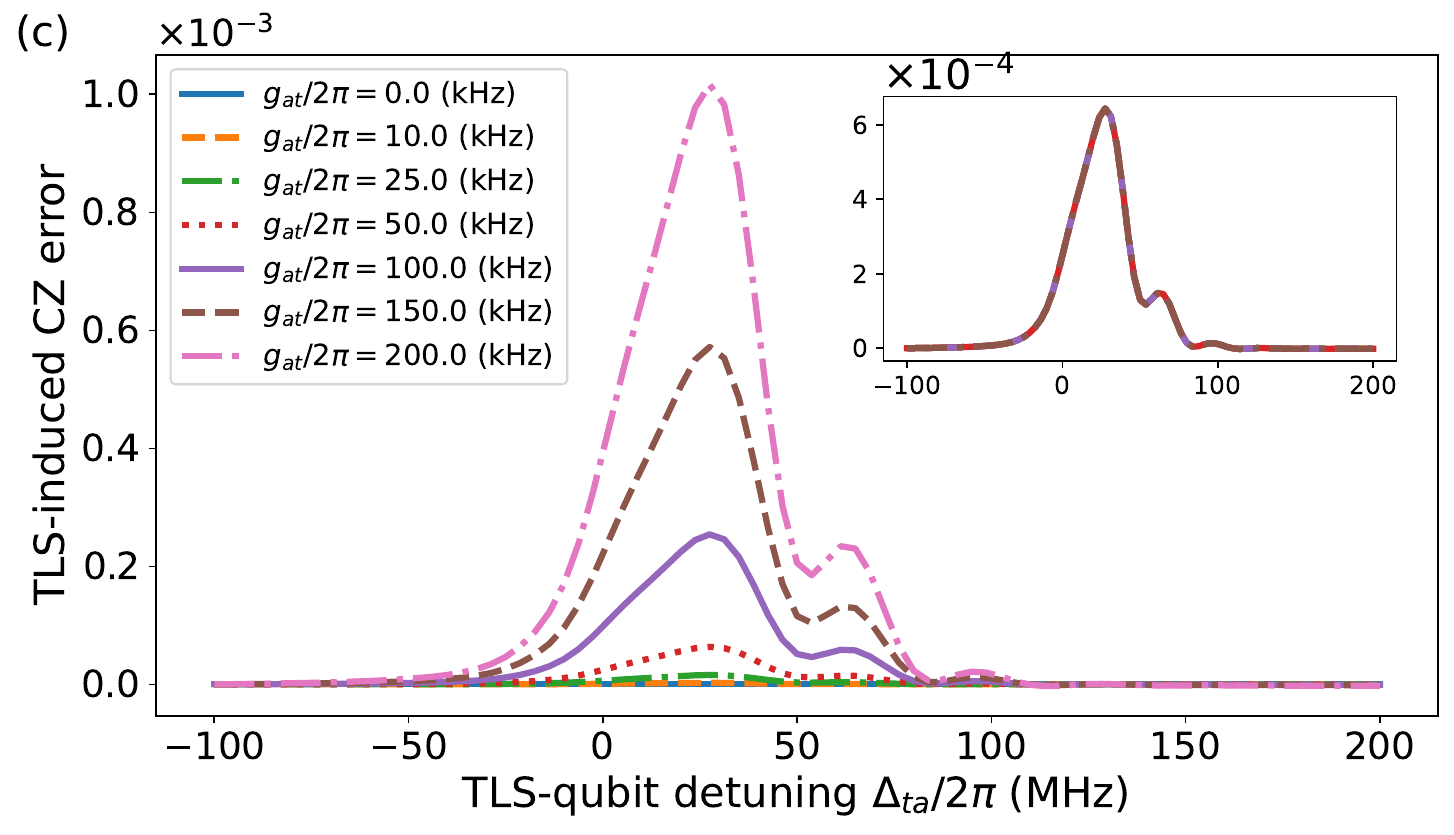}
\includegraphics[scale=0.32]{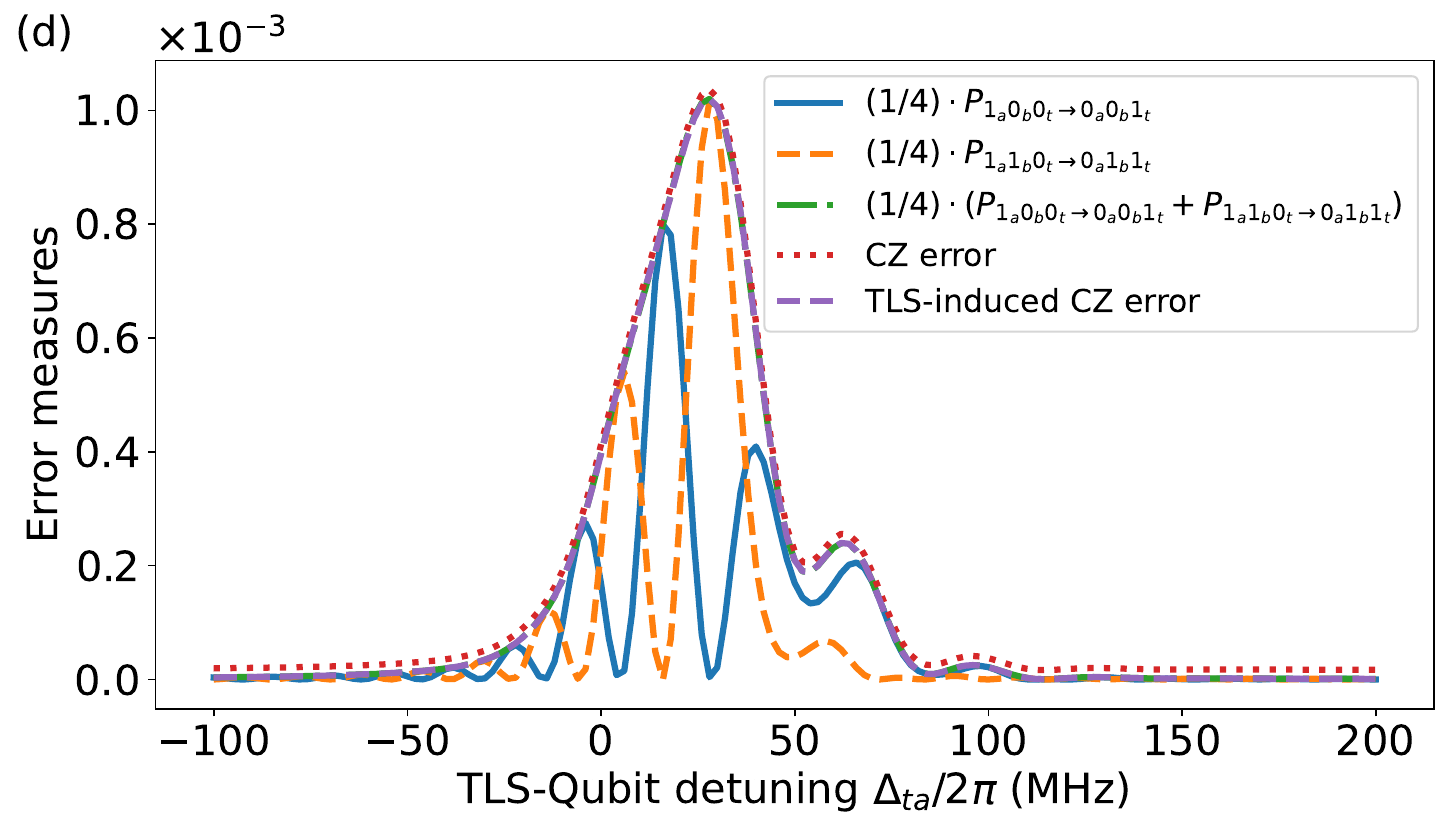}
\caption{Numerical simulation of TLS-induced error for a two-qubit $CZ_{\pi/2}$ gate: (a) Schematics of the system consisting of two fixed-frequency data qubits, denoted as $Q_a$ and $Q_b$, controlled by a tunable-frequency coupler $Q_c$. We consider a TLS that couples to the lower-frequency qubit $Q_a$ (see SM for TLS on $Q_b$ or $Q_c$). (b)–(c) CZ gate error for a $65$ ns gate, shown in the same format as panels (b) and (c) of Fig.~\ref{fig:numerical_tls_x_sim}. (d) Breakdown of the TLS-induced error in terms of the two underlying qubit-TLS transitions with the second qubit $Q_b$ in state $\ket{0}$ or $\ket{1}$ for $g_{at}/2\pi=200$ kHz.}
\label{fig:numerical_tls_cz_sim}
\end{figure}
%%%%%%%%%%%%%%%%%%%%%%%%%%%%%%%%%%%%%%%%%%%%%%%%%%%%%%%%%%%%%%%%%%%%%%%%%%

%%%%%%%%%%%%% Fig: case comparison %%%%%%%%%%%%%%%%%%%%%%%%%%%%%%%%%%%%%%%
\begin{figure}
\centering
\includegraphics[scale=0.32]{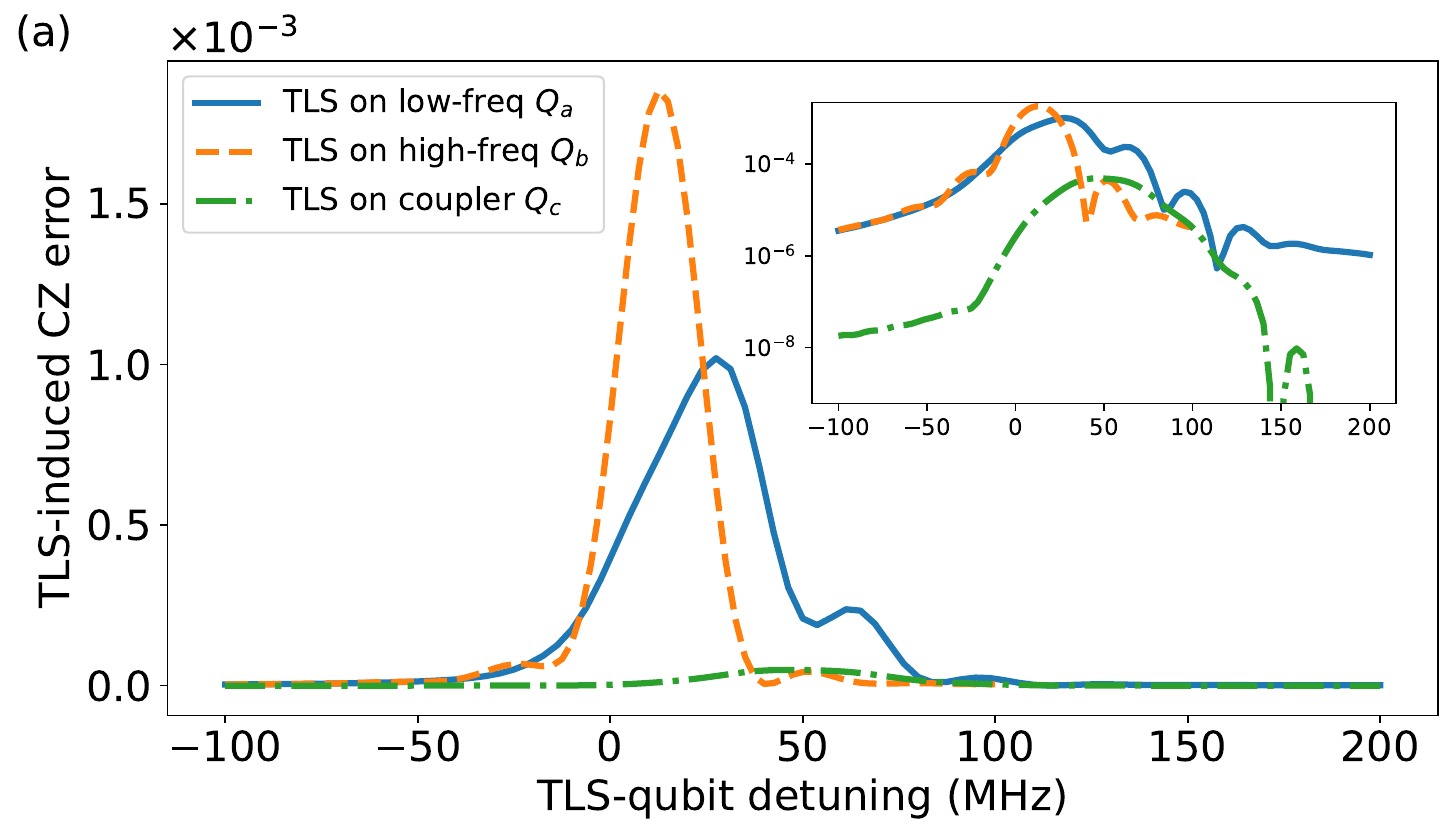}\\
\includegraphics[scale=0.32]{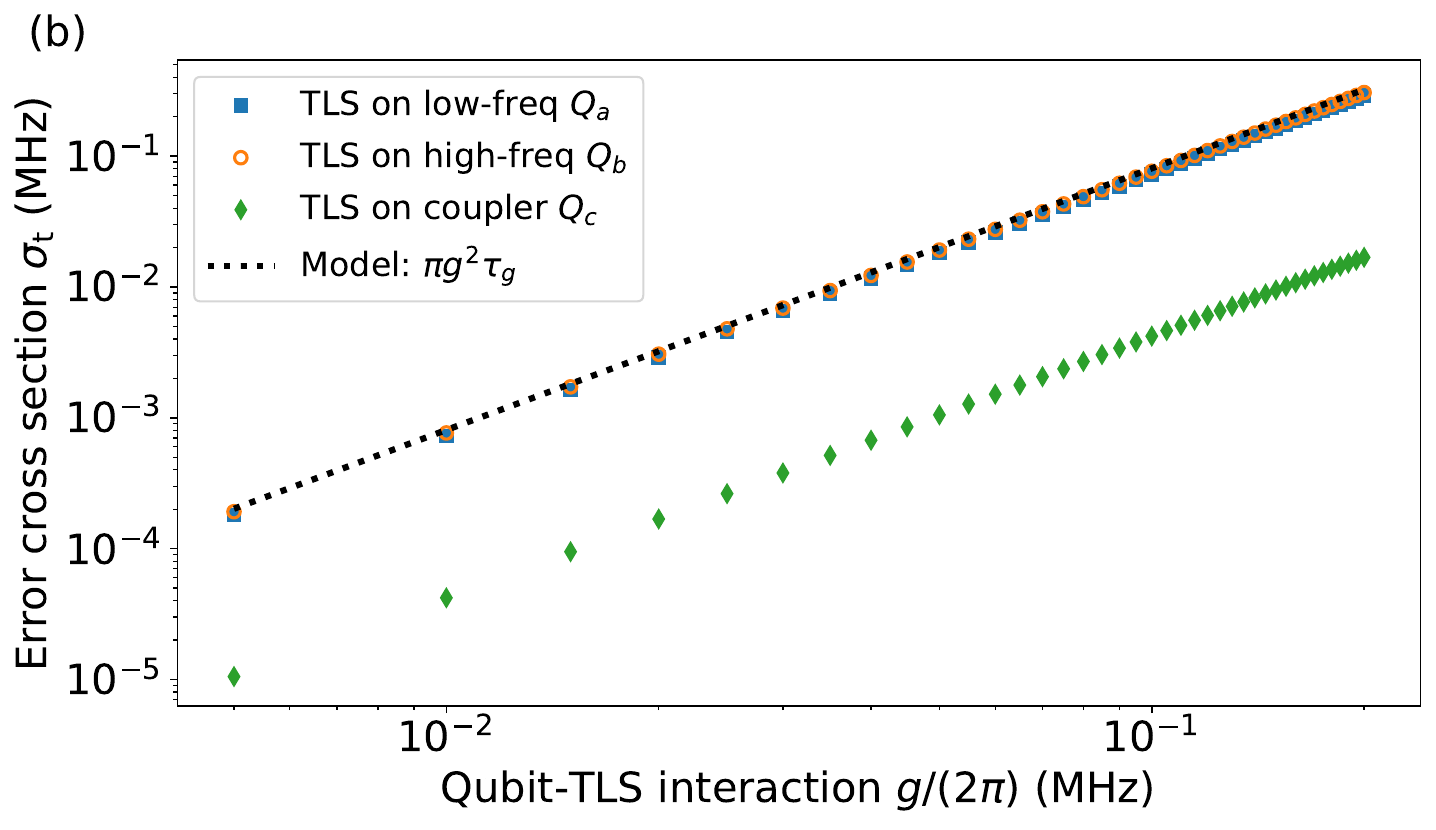}
\caption{(a) Comparison of TLS-induced CZ gate error when a TLS is coupled to (i) lower-frequency qubit $Q_a$, (ii) higher-frequency qubit $Q_b$, and (iii) coupler qubit $Q_c$. The coupling strength and gate time are $g/2\pi = 200$ kHz and $\tau_g = 65$ ns, respectively. The x-axis shows the corresponding TLS-qubit detuning for (i) and (ii). For (iii), because errors are dominated when the TLS is near-resonant with the qubits (rather than the coupler), we plot the detuning to the lower-frequency qubit. The inset plot shows the same data on a logarithmic scale. (b) Comparison of the integrated error to the universal TLS error model.}
\label{fig:3tlscases_comparison}
\end{figure}
%%%%%%%%%%%%%%%%%%%%%%%%%%%%%%%%%%%%%%%%%%%%%%%%%%%%%%%%%%%%%%%%%%%%%%%%%%

%%%%%%%%%%%%% Fig: cphase hypothesis test %%%%%%%%%%%%%%%%%%%%%%%%%%%%%%%%%%%%%%%
\begin{figure}[t!]
\centering
\includegraphics[scale=0.32]{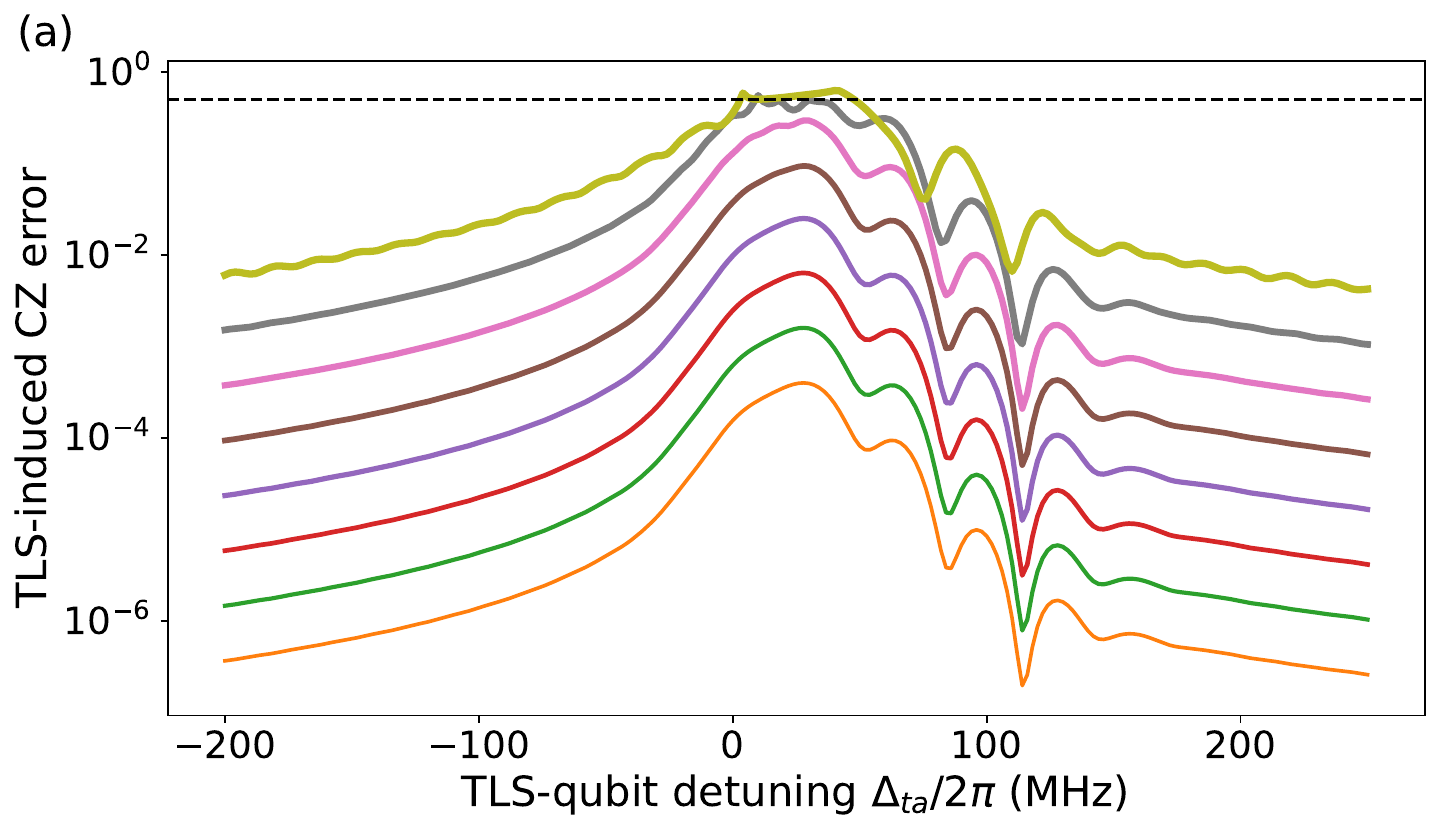}
\includegraphics[scale=0.32]{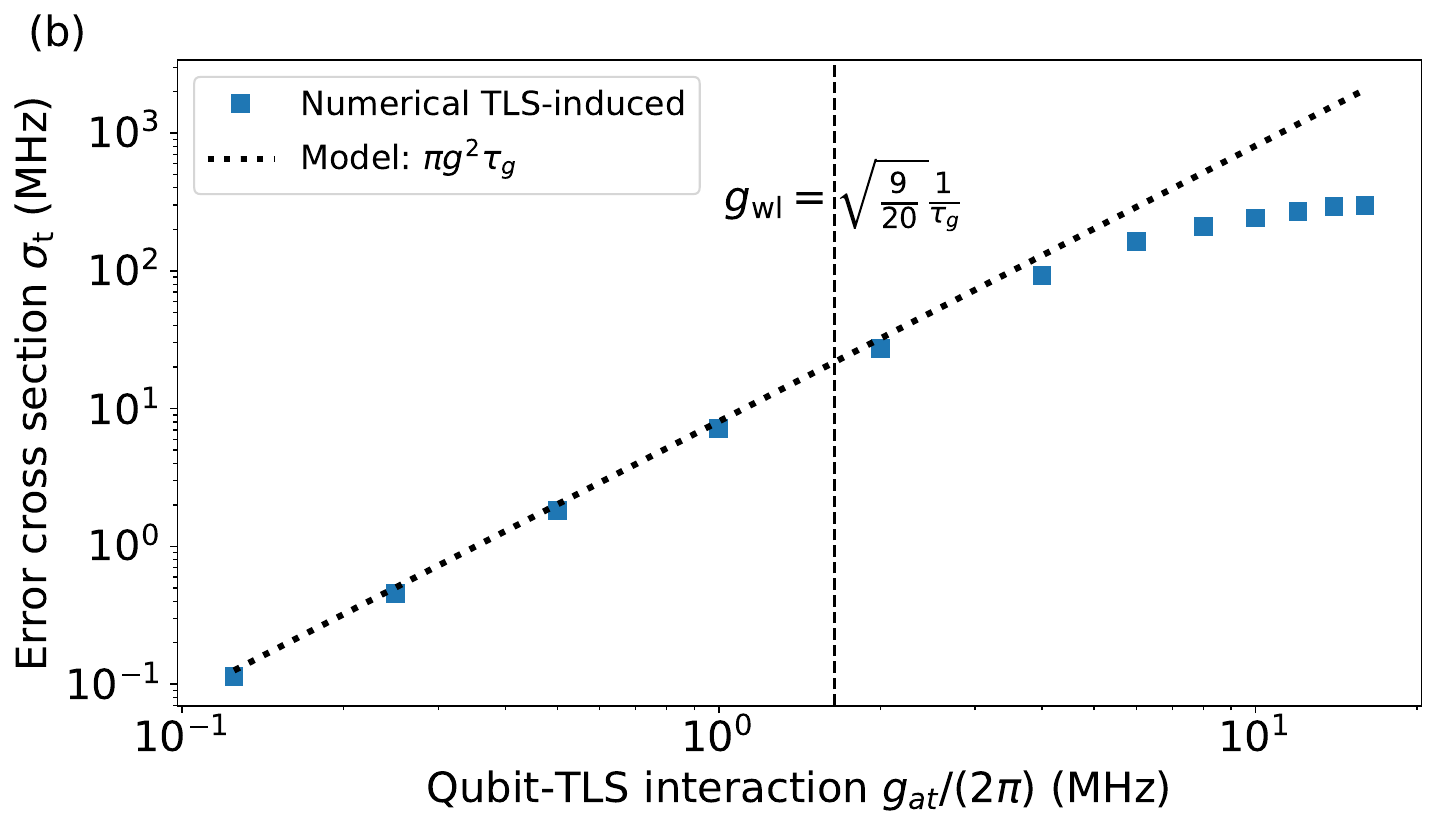}
\caption{Testing the universal TLS error model at strong coupling. The TLS is coupled to $Q_a$ with $g_{at}/2\pi$ ranging in 0.125--16 MHz. (a) TLS-induced error as a function of TLS-qubit detuning for various couplings (including only values in factors of 2). (b) Comparison between the universal error model and the integrated numerical cross section as a function of $g_{at}/2\pi$. Other simulation parameters are the same as in Fig.~\ref{fig:numerical_tls_cz_sim}.}
\label{fig:hypothesis_test}
\end{figure}
%%%%%%%%%%%%%%%%%%%%%%%%%%%%%%%%%%%%%%%%%%%%%%%%%%%%%%%%%%%%%%%%%%%%%%%%%%

\textbf{\textit{TLS on two-qubit gates}}---We further investigate TLS-induced errors in a two-qubit CPhase gate implemented with fixed-frequency qubits and a tunable coupler \cite{yan2018tunable, collodo2020implementation, xu2020high, li2020tunable, stehlik2021tunable, chu2021coupler}. The system Hamiltonian is given by
\begin{align}
\begin{split}
\hat{H}_{s} (t) &= \sum\limits_{q= a,b} \left[ \omega_q \hat{q}^{\dag}\hat{q} +\frac{a_q}{2}\hat{q}^{\dag}\hat{q}^{\dag}\hat{q}\hat{q}\right] + \omega_c(t) \hat{c}^{\dag}\hat{c} +\frac{a_c}{2}\hat{c}^{\dag}\hat{c}^{\dag}\hat{c}\hat{c} \\
& - \sum\limits_{q=a,b} g_{qc}(t) (\hat{q} - \hat{q}^{\dag}) (\hat{c} - \hat{c}^{\dag})  - g_{ab} (\hat{a} - \hat{a}^{\dag}) (\hat{b} - \hat{b}^{\dag}) ,
\color{black}
\end{split}
\label{eq:TLSCPhase-Hs(t)}
\end{align}
where $\omega_j$ and $a_j$ denote the frequency and anharmonicity of each mode $j=a,\ b, \ c$, and $g_{jk}$ is the corresponding pairwise coupling strength (see Fig.~\ref{fig:numerical_tls_cz_sim}(a)). The gate is executed via a quasi-adiabatic round-trip excursion of the coupler frequency from a regime of weak $ZZ$ interaction to one of strong $ZZ$. We incorporate a TLS by adding the Hamiltonian term
\begin{align}
\hat{H}_{\text{t}} = \omega_t \hat{s}_t^{+}\hat{s}_t^{-} - g_{jt} (\hat{j} - \hat{j}^{\dag}) (\hat{s}_t^{-} - \hat{s}_t^{+}) \;, \quad 
\label{eq:TLSCPhase-Htls}
\end{align}
where $j=a,\ b, \ c$ indicates TLS coupled to the respective qubit or the coupler. We numerically simulate each configuration and evaluate the gate error with and without the TLS. We adopt parameters similar to those used in Ref.~\cite{stehlik2021tunable}, corresponding to a Bus-Below-Qubits (BBQ) architecture with $Q_a$ being the lower-frequency qubit (see SM for details).

Figure~\ref{fig:numerical_tls_cz_sim} shows a numerical simulation for a TLS coupled to qubit $Q_a$. The pulse is optimized to implement a 65 ns controlled-Z (CZ) gate in the absence of a TLS ($g_{at}=0$). Panel (b) shows the CZ gate error as a function of the $Q_a$–TLS detuning and coupling strength, revealing a TLS-induced error peak superimposed on the baseline gate error. Panel (c) shows the TLS-induced error after baseline subtraction, exhibiting a clear $g_{at}^2$ scaling consistent with the universal model. To clarify the origin of the TLS-induced error, we plot the two distinct $Q_a$–TLS transitions, distinguished by the state of the second qubit $Q_b$. Each transition can be effectively understood in terms of our simplified treatment in Eqs.~(\ref{eq:UnivTLSmodel-Def of H_1e})--(\ref{eq:UnivTLSmodel-universality}). Panel (d) shows that the weighted sum of these transition probabilities fully accounts for the overall TLS-induced CZ error.

We also carried out similar weak-coupling parameter scans for a TLS on the higher-frequency qubit $Q_b$ and on the coupler $Q_c$ (see SM). Figure~\ref{fig:3tlscases_comparison} compares the three configurations for a TLS coupling of 200 kHz. Panel (a) shows that a TLS on $Q_b$ yields a narrower but higher error peak. The narrower error peak for a TLS on $Q_b$ arises from its smaller frequency shift during the gate operation in the BBQ architecture, tens of MHz compared to roughly 100 MHz for $Q_a$. Panel (b) shows that despite the distinct frequency response, the integrated errors for both cases agree within 10\% with the universal error model. We attribute this small deviation primarily to the strong hybridization with the coupler mode. This is supported by the result that a TLS on $Q_c$ produces an order-of-magnitude smaller error compared to the qubits, as the underlying error mechanism, qubit-TLS transitions, occurs only indirectly through the coupler.  

To test the range of validity of the universal TLS error model, we perform a further scan for a TLS on $Q_a$ with $g_{at}/2\pi$ up to 16 MHz, shown in Fig.~\ref{fig:hypothesis_test}. The TLS-induced error exhibits a $g_{at}^2$ scaling at weak coupling and saturates at a gate error of approximately 0.5 at higher coupling (Panel (a)). Panel (b) compares the numerically integrated errors from panel (a) with the universal model, showing good agreement for $g_{at}/2\pi$ up to a few MHz, beyond which higher-order corrections to the excitation swap and phase error become appreciable. We can estimate where the model begins to break down using the time-independent form of Eq.~(\ref{eq:UnivTLSmodel-Def of H_1e}): requiring that the net 4th-order corrections to $\sigma_t$ be $\leq 10\%$ of the 2nd-order contributions yields the weak limit $g_{\text{wl}}\approx \sqrt{9/20 } \ (1/\tau_g)$ (vertical dashed line in panel (b)).

\textbf{\textit{Prediction of gate error distributions}}--- Unlocking the full power of our results requires some experimental knowledge of the TLS distribution. TLS $g$ values can be measured directly, at least for TLSs strong enough to stand out from the background of weaker TLSs \cite{martinis2005decoherence, lisenfeld2016decoherence, klimov2018fluctuations, carroll2022dynamics, minguzzi2026sub}. In this way it becomes practical to measure $g$ for a statistical sampling of the most important TLSs.

The strongest TLSs generally occur in the Josephson junction tunnel barrier, with $g/2\pi$ often exceeding 10 MHz \cite{martinis2005decoherence, shalibo2010lifetime, chen2024phonon}. In Fig.~\ref{fig:hypothesis_test}, we see that a 16 MHz TLS coupling can cause a devastating error of 1\% if it lies anywhere in a range of over 300 MHz.  Our results thus enable quantitative assessment of TLS impact, a key step in identifying and remediating sources of gate error.

In general, a gate interacts with many TLSs, most of which are weakly coupled. Using perturbation theory, we show that the errors from individual TLSs add linearly under the same conditions where the universal model applies (see SM). We can therefore write the error from $N$ TLSs during a single-qubit gate as
\begin{align}
E_{\text{1Q}} \approx \sum\limits_{j\in \text{TLSs}} \eta_{\text{1Q}}\pi g_{jq}^2 \tau_g w_q(\Delta_{jq})\;,
\label{eq:StatTLSmodel-E_(1Q)}
\end{align}
where $w_q$ is the normalized error profile that maps the universal error cross section in Eq.~(\ref{eq:UnivTLSmodel-universality}) to the error profile of a specific single-qubit gate, as illustrated in Fig.~\ref{fig:numerical_tls_x_sim}(c). The factor $\eta_{\text{1Q}}$ is $1$ for projected error and $2/3$ for reduced error. 

For a two-qubit gate, accounting for TLS contributions from both qubits and the coupler gives
\begin{align}
E_{\text{2Q}} \approx \sum\limits_{q\in \{a,b,c\}} \sum\limits_{j\in \text{TLSs}} \eta_q\pi g_{jq}^2 \tau_g A_q w_q(\Delta_{jq})\;,
\label{eq:StatTLSmodel-E_(2Q)}
\end{align}
where $A_q$ captures gate-specific deviations from universality and $w_q$ is the normalized error profile as shown in Fig.~\ref{fig:3tlscases_comparison}(a). For the two-qubit gate studied here, we find $A_a \approx A_b \approx 1$ (no significant deviation from universality), whereas coupler TLSs have much weaker impact, with $A_c \approx 0.1$ (Fig.~\ref{fig:3tlscases_comparison}). The factor $\eta_q$ is $1$ for projected error and $4/5$ for reduced-channel error.
  
The microscopic TLS configuration during circuit operation is generally unknown because TLS frequencies fluctuate unpredictably in time. Assuming a uniform TLS probability density over the relevant frequency range \cite{phillips1987tls}, we characterize the TLS ensemble by a stationary coupling-strength distribution $D(g)$, defined as the TLS density per unit
coupling strength and unit frequency. The ensemble-averaged error for a two-qubit gate is then
\begin{align}
E_{\text{2Q}}^{\text{avg}} \approx  \sum\limits_{q\in \{a,b,c\}} \eta_q\pi A_q \tau_g \int dg \, D_q(g) g^2 \;.
\label{eq:StatTLSmodel-E_(2Q) simple}
\end{align}

A more interesting and powerful way to characterize the TLS impact is the \textit{distribution} of gate error rates. For detunings uniformly distributed over $[\Delta_q^-,\Delta_q^+]$ of bandwidth $B_q=\Delta_q^+-\Delta_q^-$, the error profile $w_q$ induces the density $p_{w_q}(u)=B_q^{-1}\int_{\Delta_q^-}^{\Delta_q^+}d\Delta'\,\delta_{\mathrm{D}}[u-w_q(\Delta')]$, where $\delta_{\mathrm{D}}$ is the Dirac delta function. Writing $C_q=\eta_q\pi A_q\tau_g$ (or $C_q=\eta_{\text{1Q}}\pi\tau_g$ for a single-qubit gate) and $\rho_q(g)=D_q(g)/\int_0^\infty dg'\,D_q(g')$, the product $e=C_qg^2u$ gives the single-TLS error distribution
\begin{align}
p_q(e)=\int_0^\infty dg\,\frac{\rho_q(g)}{C_qg^2}\,
p_{w_q}\!\left(\frac{e}{C_q g^2}\right)\;.
\label{eq:StatTLSmodel-p_single}
\end{align}
For specified TLS counts and statistically independent contributions, the total error distribution is the convolution of the single-TLS distributions. For a list of measured couplings, each distribution is conditioned on its measured $g$, without requiring a smooth $D_q(g)$. Alternatively, Monte Carlo sampling of couplings and detunings, or sampling detunings and summing over measured couplings, yields the total error distribution using Eq.~(\ref{eq:StatTLSmodel-E_(1Q)}) or (\ref{eq:StatTLSmodel-E_(2Q)}).

\textbf{\textit{Conclusion}}---In this work, we developed a detailed theoretical and numerical analysis of TLS-induced errors in single- and two-qubit superconducting gates. We presented a reduced analytical model with generic frequency control that captures gate errors in the weak-coupling, short-time regime. The dominant contribution arises from qubit–TLS excitation swap, with smaller accompanying phase effects. To model fluctuating TLS defects statistically, we introduced the error cross section and showed that it follows a leading-order universal expression independent of the control. We verified it in realistic simulations of microwave-activated single-qubit \cite{motzoi2009simple,chow2010optimized,lucero2010reduced,chen2016measuring,gambetta2011analytic,mckay2017efficient} and quasi-adiabatic flux-activated CPhase gates \cite{yan2018tunable,collodo2020implementation,xu2020high,li2020tunable,stehlik2021tunable,chu2021coupler,goto2022double,li2024realization}. We expect the universality to hold approximately across diverse gate implementations, such as microwave-activated cross-resonance \cite{paraoanu2006microwave, rigetti2010fully, sheldon2016procedure, magesan2020Effective, tripathi2019operation, malekakhlagh2020first-principles, sundaresan2020reducing, heya2021cross, wei2022hamiltonian, malekakhlagh2022mitigating, itoko2024three}, CZ and iSWAP gates using simultaneous qubit and coupler flux control \cite{arute2019quantum, foxen2020demonstrating, sung2021realization, ding2023high}, and parametric rf-flux gates \cite{caldwell2018parametrically, didier2018analytical, reagor2018demonstration, sete2021parametric}, though the extent of agreement remains to be established.
	
\textbf{\textit{Acknowledgements}}---We acknowledge helpful discussions with IBM Quantum members Jim Hannon, Holger Haas, Marie Lu, Alireza Seif, Muir Kumph, Leah Weiss, George Stehlik and Sami Rosenblatt.
%%%%%%%%%%%%%%%%%%%%%%%%%%%%%%%%%%%%%%%%%%%%%%%%%%%%%%%%%%%%%%%%%%%%%%%%%%%%%%%%%%%%%%%%%%%%%%%%%%%%%%%%%%%

\appendix
\clearpage
\onecolumngrid
\begin{center}
\textbf{\large Supplementary Material for\\[3pt]
``Unified Picture of Gate Errors from Qubit-Defect Interactions''}\\[6pt]

{\normalsize
Moein Malekakhlagh\textsuperscript{1},
Jerry Tersoff \textsuperscript{1},
}\\[6pt]

{\normalsize
\textsuperscript{1} IBM Quantum, Thomas J. Watson Research Center, 1101 Kitchawan Rd, Yorktown Heights, NY, 10598, USA\\
}
\end{center}
\twocolumngrid
%%%%%%%%%%%%%%% App: Coh TLS model %%%%%%%%%%%%%%%%%
\section{Canonical TLS model}
\label{App:CohTLSModel}

In this appendix, we analyze a canonical TLS model, in which a single qubit interacts with a TLS. We show that, assuming a coherent interaction, the leading-order error contribution is a population decay of order $O(g_{qt}^2\tau_g^2)$, where $g_{qt}$ is the qubit-TLS coupling strength and $\tau_g$ is the gate time. Beyond decay, this model also predicts a phase shift on the qubit; however, the associated error only arises at order $O(g_{qt}^4\tau_g^4)$. Moreover, we provide a formal derivation of the universal error model considering time-independent and time-dependent cases. 

We assume a Jaynes-Cummings Hamiltonian model
\begin{align}
\hat{H} = \omega_{q}(t)\hat{s}_q^+\hat{s}_q^- + \omega_{t}(t) \hat{s}_t^{+}\hat{s}_t^{-} + g_{qt} (\hat{s}_q^+\hat{s}_t^{-} + \hat{s}_q^-\hat{s}_t^{+}) \;, 
\label{Eq:CohTLSModel-Def of H}
\end{align}
with subscripts $q$, $t$ denoting the qubit and TLS. In the frame rotating with qubit frequency defined by $\hat{U}_{\text{rf}}(t) \equiv \exp[-i\int^{t} dt' \omega_q(t')(\hat{s}_q^+\hat{s}_q^- + \hat{s}_t^{+}\hat{s}_t^{-})]$, the Hamiltonian in the single-excitation subspace reads
\begin{align}
\hat{H}_{1e}(t)  = \begin{bmatrix}
0  & g_{qt} \\
g_{qt} & \Delta_{tq}(t)
\end{bmatrix} \;,
\label{Eq:CohTLSModel-Def of H_1e}
\end{align}
where $\Delta_{tq}(t)\equiv \omega_t(t)-\omega_q(t)$ is the TLS-qubit detuning. In the following, we analyze the universal TLS error model considering first the time-independent case, and then generalize to the time-dependent case.   

\subsection{Time-independent detuning}
\label{SubApp:CohTLSModel-TimeIndep}
Here, the corresponding time evolution operator at gate time $\tau_g$ is
\begin{align}
\begin{split}
\hat{U}_{1e}(\tau_g,0) = e^{-i \hat{H}_{1e} \tau_g} \;,
\end{split}
\label{Eq:CohTLSModel-U_1e}
\end{align}
which can be solved exactly. To represent the unitary, we use the following generic $SU(2)$ parameterization 
\begin{align}
\hat{U}_{1e}(\tau_g,0) = \begin{bmatrix}
\sqrt{1-p_{q \leftrightarrow t}}e^{i\alpha_q} & -\sqrt{p_{q \leftrightarrow t}}e^{i\beta_t}\\
\sqrt{p_{q \leftrightarrow t}}e^{-i\beta_t} & \sqrt{1-p_{q \leftrightarrow t}}e^{-i\alpha_q}
\end{bmatrix} \;,
\label{Eq:CohTLSModel-SU(2) parameterization}
\end{align}
with transition probability $p_{q\leftrightarrow t}$, and phases $\alpha_q$ and $\beta_t$. Focusing on the qubit, the population decay to the TLS reads
\begin{align}
\begin{split}
p_{q \leftrightarrow t} & = 2 g_{qt}^2 \frac{1-\cos(2\omega_R \tau_g)}{4\omega_R^2} \\
&= 2g_{qt}^2 \frac{1-\cos(\Delta_{tq} \tau_g)}{\Delta_{tq}^2} + O(g_{qt}^4/\Delta_{tq}^4, g_{qt}^4\tau_g/\Delta_{tq}^3) \;,
\end{split}
\label{Eq:CohTLSModel-p(tg)}
\end{align}
where $\omega_R \equiv \sqrt{(\Delta_{tq}/2)^2 + g_{qt}^2}$ is the Rabi rate, and in the second line we performed a leading-order perturbative expansion in $g_{qt}/\Delta_{tq}$. Furthermore, the accumulated qubit phase is found as: 
\begin{align}
\begin{split}
\alpha_q &= \arctan \left[\frac{\Delta_{tq}}{2\omega_R} \tan \left(\omega_R \tau_g\right)\right] - \frac{\Delta_{tq} \tau_g}{2} \\
& = \frac{g_{qt}^2\tau_g}{\Delta_{tq}} -\frac{g_{qt}^2\sin(\Delta_{tq}\tau_g)}{\Delta_{tq}^2} + O(g_{qt}^4/\Delta_{tq}^4, g_{qt}^4\tau_g/\Delta_{tq}^3) \;.
\end{split}
\label{Eq:CohTLSModel-alpha(tg)}
\end{align}

We next compute the TLS-ground-projected error. From Eqs.~(\ref{Eq:CohTLSModel-SU(2) parameterization})--(\ref{Eq:CohTLSModel-alpha(tg)}), the corresponding effective Kraus operator when the TLS is in ground can be written as
\begin{align}
\hat{U}_{q|0} = 
\begin{bmatrix}
1 & 0 \\
0 & \sqrt{1-p_{q \leftrightarrow t}}e^{i\alpha_q}
\end{bmatrix} \;.
\label{Eq:CohTLSModel-Def of Uq}
\end{align}
In the absence of a TLS, where $p_{q\leftrightarrow t} = 0$ and $\alpha_q=0$, the ideal operation should be $\hat{U}_i = \hat{I}_{2\times 2}$. The projected fidelity using the expression from Ref.~\cite{pedersen2007fidelity} is:
\begin{align}
F(\hat{U}_{q|0}, \hat{U}_i) \equiv \frac{\Tr\left(\hat{U}_{q|0}\hat{U}_{q|0}^{\dag}\right)}{d(d+1)} + \frac{\left|\Tr\left(\hat{U}_{q|0}^{\dag}\hat{U}_i\right)\right|^2}{d(d+1)} \;.
\label{Eq:CohTLSModel-Def of F_avg}
\end{align}
Inserting $\hat{U}_{q|0}$ in Eq.~(\ref{Eq:CohTLSModel-Def of Uq}), $\hat{U}_i = \hat{I}_{2\times 2}$, and $d=2$, yields
\begin{align}
\begin{split}
F & = \frac{2-p_{q \leftrightarrow t}}{3} + \frac{\sqrt{1-p_{q \leftrightarrow t}}}{3}\cos(\alpha_q) \\
& =  1 - \Big(\underbrace{\frac{p_{q \leftrightarrow t}}{2}+\frac{p_{q \leftrightarrow t}^2}{24}}_{\equiv E_{\text{t}}^{\text{decay}}}\Big) - \underbrace{\frac{\alpha_q^2}{6}}_{\equiv E_{\text{t}}^{\text{dephase}}} + O(g_{qt}^6\tau_g^6) \;.
\label{Eq:CohTLSModel-F_avg Sol}
\end{split}
\end{align}
In the final step, we expanded to leading order under the assumptions $p_{q\leftrightarrow t} \ll 1$ and $\alpha_q \ll 1$, allowing the TLS-induced decay and phase errors to be identified separately. From Eqs.~(\ref{Eq:CohTLSModel-p(tg)})--(\ref{Eq:CohTLSModel-alpha(tg)}), the leading terms in $E_{\text{t}}^{\text{decay}}$ and $E_{\text{t}}^{\text{dephase}}$ scale as $g_{qt}^2\tau_g^2$ and $g_{qt}^4\tau_g^4$, respectively, indicating that the phase error is a higher-order and thus weaker contribution. 

Returning to the universality, integrating the TLS-induced error $E_{\text{t}} \equiv 1-F = (1/2)p_{q \leftrightarrow t} + O(g_{qt}^4\tau_g^4)$, with $p_{q \leftrightarrow t}$ from the second line of Eq.~(\ref{Eq:CohTLSModel-p(tg)}), recovers the universal error model for the cross section:
\begin{align}
\sigma_{\text{t}} = \int_{-\infty}^{\infty} d\Delta_{tq} E_{\text{t}} = \pi g_{qt}^2 \tau_g + O(g_{qt}^4\tau_g^3) \;,
\label{Eq:CohTLSModel-hypothesis}
\end{align}
up to the leading $g_{qt}^2$ order.

\subsection{Time-dependent detuning}
\label{SubApp:CohTLSModel-Timedep}
With a generic control $\Delta_{tq}(t)$, the time-dependent dynamics have no closed-form solution. In the weak-interaction, short-time regime of interest, we therefore use the Magnus expansion \cite{magnus1954exponential, blanes2009magnus, blanes2010pedagogical, puzzuoli2023algorithms} to compute the propagator.

We first reexpress the Hamiltonian in the interaction frame defined by the diagonal part of Hamiltonian~(\ref{Eq:CohTLSModel-Def of H_1e}): 
\begin{align}
\begin{split}
\hat{H}_{1e,I}(t)  &\equiv  \hat{U}_{\text{diag}}^{\dag}(t)\hat{H}_{1e}(t)\hat{U}_{\text{diag}}(t) - i \hat{U}_{\text{diag}}^{\dag}(t)\dot{\hat{U}}_{\text{diag}}(t)\\
& = \begin{bmatrix}
0  & g_{qt,I}(t) \\
g_{qt,I}^*(t) & 0
\end{bmatrix} \;,
\end{split}
\label{Eq:CohTLSModel-Def o H_1e,I(t)}
\end{align}
where the interaction-frame unitary is $\hat{U}_{\text{diag}}(t)\equiv \exp[-i\int_{0}^{t} dt' \, \hat{H}_{1e,\text{diag}}(t')]$ with $\hat{H}_{1e,\text{diag}}(t)\equiv \text{diag}[0,\Delta_{tq}(t)]$. The interaction-frame qubit-TLS coupling is obtained as
\begin{align}
\begin{split}
g_{qt,I}(t) & = g_{qt}e^{-i \int_{0}^{t} dt' \Delta_{tq}(t')}  \\
& = g_{qt}e^{-i [\Delta_{tq} t + \phi_{tq}(t)]}\;, 
\end{split}
\label{Eq:CohTLSModel-Def o g_qt,I(t)}
\end{align}
where in the second line we decompose the detuning into static and dynamic components, $\Delta_{tq}(t) = \Delta_{tq} + \delta_{tq}(t)$, and evaluate the integral explicitly, where $\phi_{tq}(t)\equiv \int_{0}^{t}dt'\, \delta_{tq}(t')$.

We next compute the qubit–TLS transition probabilities using the Magnus expansion, 
\begin{align}
& \hat{U}_{1e,I}(\tau_g, 0)  = e^{-i \hat{G}_I(\tau_g,0)} \;,
\end{align}
with the Magnus generator expanded perturbatively,
\begin{align}
\hat{G}_I(\tau_g,0) = \hat{G}_I^{(1)}(\tau_g,0) + \hat{G}_I^{(2)}(\tau_g,0) + \dots \;.
\end{align}
The first-order Magnus generator is obtained as the time integral of $\hat{H}_{1e,I}(t)$ from Eq.~(\ref{Eq:CohTLSModel-Def o H_1e,I(t)}):
\begin{align}
\hat{G}_I^{(1)}(\tau_g,0)  = \int_{0}^{\tau_g} dt' \hat{H}_{1e,I}(t') \;.
\label{Eq:CohTLSModel-Def o G^(1)}
\end{align}
The corresponding interaction-frame time-evolution operator $\hat{U}_{1e,I}^{(1)} = \exp[-i\hat{G}_I^{(1)}]$ can be expressed as
\begin{align}
\hat{U}_{1e,I}^{(1)}(\tau_g,0) = 
\begin{bmatrix}
\cos(\theta_{qt}) & -e^{i\beta_{t}}\sin(\theta_{qt}) \\
e^{-i\beta_{t}}\sin(\theta_{qt}) & \cos(\theta_{qt})
\end{bmatrix} \;,
\label{Eq:CohTLSModel-U_(1e,I)^(1)}
\end{align}
with transition angle $\theta_{qt}$ found as
\begin{align}
\theta_{qt} \equiv \left| \int_{0}^{\tau_g} dt' g_{qt} e^{-i [\Delta_{tq} t' + \phi_{tq}(t')]} \right| \;,
\label{Eq:CohTLSModel-Def of theta_qt}
\end{align}
and an accompanying phase $\beta_{t}$ given by
\begin{align}
\tan(\beta_{t}) = \frac{\int_{0}^{\tau_g} dt' g_{qt} \cos[\Delta_{tq} t' + \phi_{tq}(t')]}{\int_{0}^{\tau_g} dt' g_{qt} \sin[\Delta_{tq} t' + \phi_{tq}(t')]} \;.
\label{Eq:CohTLSModel-Def of phi_qt}
\end{align}
The qubit-TLS transition probability is obtained from Eqs.~(\ref{Eq:CohTLSModel-U_(1e,I)^(1)})--(\ref{Eq:CohTLSModel-Def of theta_qt}) as
\begin{align}
\begin{split}
p_{q\leftrightarrow t} &= \sin^2(\theta_{qt}) \\
&= \left|\int_{0}^{\tau_g} dt' g_{qt}e^{-i [\Delta_{tq}t'+\phi_{tq}(t')]}\right|^2 + O(g_{qt}^4\tau_g^4) \;,
\end{split}
\label{Eq:CohTLSModel-p_(t<>q)}
\end{align}
where, in the second line, we expand $\sin(\theta_{qt})$ and keep the leading $O(g_{qt}^2\tau_g^2)$ term. This is equivalent to employing the Dyson series \cite{dyson1949radiation, puzzuoli2023algorithms, malekakhlagh2025efficient} from the outset to write $\hat{U}_{1e,I}(\tau_g, 0) = \hat{I}-i\hat{G}_I^{(1)}(\tau_g,0) + O(2)$, applicable when full analytical Magnus exponentiation is intractable (see many-TLS treatment in Appendix~\ref{App:ManyTLSModel}).  

%%%%%%%%%%%%% Fig: case comparison %%%%%%%%%%%%%%%%%%%%%%%%%%%%%%%%%%%%%%%
\begin{figure*}
\centering
\includegraphics[scale=0.340]{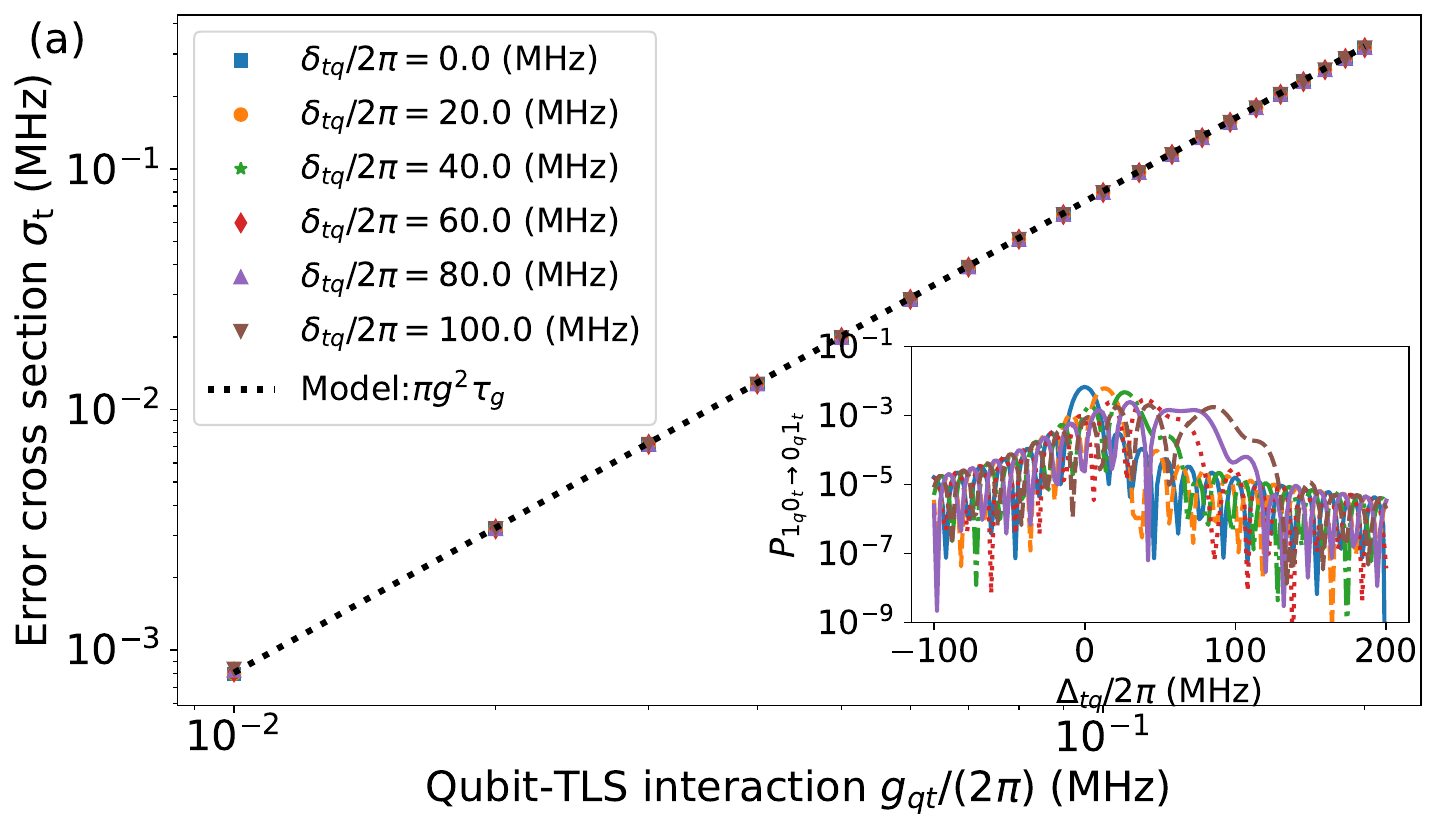}
\includegraphics[scale=0.340]{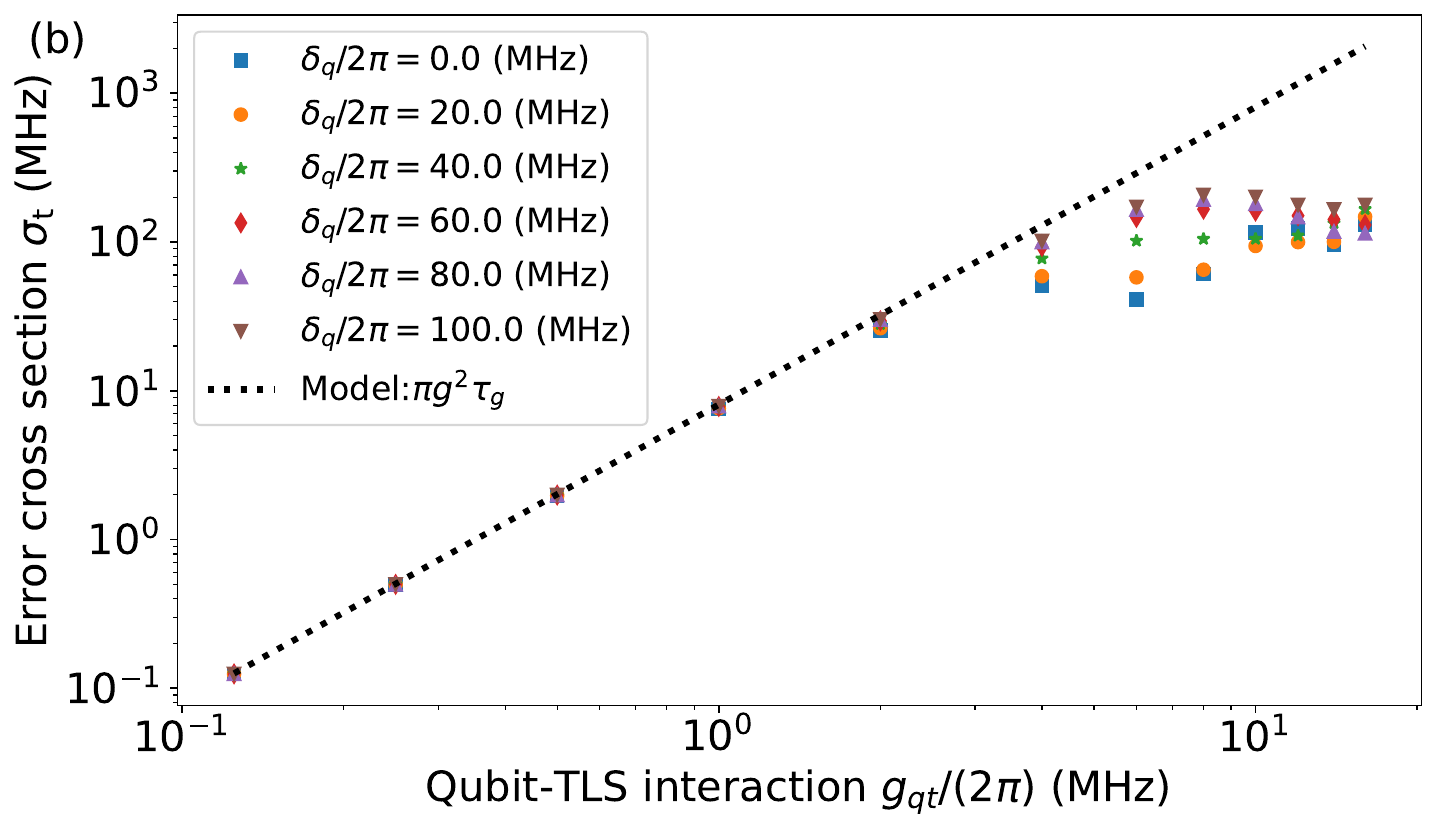}
\caption{Testing the universal TLS error model using numerical simulations of Hamiltonian~(\ref{Eq:CohTLSModel-Def of H}). The static TLS-qubit detuning $\Delta_{tq}$ is swept in $[-100,200]$ MHz, the dynamic detuning amplitude $\delta_{tq}(t)$ in [0,100] MHz for a pulse time of $\tau_p = 65$ ns. (a) A weak coupling parameter scan showing excellent agreement between the universal error model and numerically integrated error. The inset shows the frequency dependence of the response at the largest coupling, $g_{qt}/2\pi=200$ kHz, for various pulse amplitudes (same curve colors as the main plot). (b) Strong coupling scan up to 16 MHz, illustrating the onset of deviation from the universal error model.}
\label{Fig:toy_tls_hypothesis_test}
\end{figure*}
%%%%%%%%%%%%%%%%%%%%%%%%%%%%%%%%%%%%%%%%%%%%%%%%%%%%%%%%%%%%%%%%%%%%%%%%%%

At this stage, we can verify the universal TLS error model, starting from Eq.~(\ref{Eq:CohTLSModel-p_(t<>q)}). Integrating over the TLS-qubit detuning $\Delta_{tq}$ yields:
\begin{align}
\begin{split}
\sigma_{\text{t}}&=\int_{-\infty}^{\infty} d\Delta_{tq} \frac{p_{q\leftrightarrow t}}{2}  = \frac{g_{qt}^2}{2} \int_{-\infty}^{\infty} d\Delta_{tq} \int_{0}^{\tau_g} dt' \int_{0}^{\tau_g} dt'' \\
& \times \Big\{e^{+i [\Delta_{tq}t'+\phi_{tq}(t')]}e^{-i [\Delta_{tq}t''+\phi_{tq}(t'')]} \Big\} \\
& = \frac{g_{qt}^2}{2} \int_{0}^{\tau_g} dt' \int_{0}^{\tau_g} dt'' \Big\{2\pi \delta_D(t'-t'') e^{+i [\phi_{tq}(t')- \phi_{tq}(t'')]} \Big\} \\
& = \pi g_{qt}^2 \tau_g \;,
\end{split}
\label{Eq:CohTLSModel-universal error}
\end{align}
where we use the identity $\int_{-\infty}^{\infty} d\Delta \exp(i \Delta (t-t')) = 2\pi \delta_{D}(t-t')$ to reduce the expression to the universal form. Therefore, in summary, for arbitrary frequency control $\delta_{tq}(t)$, the integrated error obeys universality up to the leading $g_{qt}^2\tau_g^2$ order. 

While universality emerges at the level of the first-order Magnus term, we also present the second-order Magnus contribution that captures the qubit phase shift $\alpha_q$. The second-order generator is given by:
\begin{align}
\hat{G}^{(2)}(\tau_g, 0)  = -\frac{i}{2} \int_{0}^{\tau_g} dt' \int_{0}^{t'} dt'' [\hat{H}_{1e,I}(t'),\hat{H}_{1e,I}(t'')] \;.
\label{Eq:CohTLSModel-Def o G^(2)}
\end{align}
Replacing $\hat{H}_{1e,I}(t)$ from Eq.~(\ref{Eq:CohTLSModel-Def o H_1e,I(t)}), and evaluating the commutator, yields an effective diagonal generator (frequency shift) as
\begin{align}
\hat{G}^{(2)}(\tau_g, 0) = \begin{bmatrix}
-\alpha_{q} & 0 \\
0 & +\alpha_{q} 
\end{bmatrix} \;,
\end{align}
where $\alpha_q$ is obtained as
\begin{align}
\begin{split}
\alpha_{q} = g_{qt}^2 \int_{0}^{\tau_g} dt' \int_{0}^{t'} dt'' &\sin \Big[\Delta_{tq}(t'-t'')\\
&+\phi_{tq}(t')-\phi_{tq}(t'')\Big] \;.
\end{split}
\label{Eq:CohTLSModel-Def o alpha_q^(2)}
\end{align}

Equation~(\ref{Eq:CohTLSModel-Def o alpha_q^(2)}) directly connects with the familiar dispersive shift under an adiabatic approximation (second line of Eq.~(\ref{Eq:CohTLSModel-alpha(tg)})). To show this, we define new integration variables $t'-t''\rightarrow s$ and $t''\rightarrow t$ and rewrite Eq.~(\ref{Eq:CohTLSModel-Def o alpha_q^(2)}) as
\begin{align}
\begin{split}
\alpha_{q} & = g_{qt}^2 \int_{0}^{\tau_g} dt \int_{0}^{\tau_g-t} ds \sin \Big[\Delta_{tq}s +\phi_{tq}(s+t)-\phi_{tq}(t)\Big] \\
& \approx g_{qt}^2 \int_{0}^{\tau_g} dt \int_{0}^{\tau_g-t} ds \sin \Big[\Delta_{tq}(t) s\Big]  \\
& = \int_{0}^{\tau_g} dt \frac{g_{qt}^2}{\Delta_{tq}(t)} - \int_{0}^{\tau_g} dt\frac{g_{qt}^2\cos[\Delta_{tq}(t)(\tau_g-t)]}{\Delta_{tq}(t)} \;.
\end{split}
\label{Eq:CohTLSModel-adiabatic alpha_q^(2)}
\end{align}
In the second line of Eq.~(\ref{Eq:CohTLSModel-adiabatic alpha_q^(2)}), we assume the detuning changes slowly in time, allowing us to approximate $\phi(t+s)-\phi(t)=\int_{t}^{t+s}dt'\delta_{tq}(t')\approx \delta_{tq}(t)s$, corresponding to an adiabatic approximation where the phase changes linearly with time. The third line gives the explicit result of the $s$-integration. Under the assumption of time-independent detuning $\Delta_{tq}$, the third line reduces to Eq.~(\ref{Eq:CohTLSModel-alpha(tg)}) as expected. Lastly, we reiterate that based on Eq.~(\ref{Eq:CohTLSModel-F_avg Sol}) the phase error, $E^{\text{phase}} \propto \alpha_q^2 \propto g_{qt}^4\tau_g^4$, is a fourth-order effect in the coupling strength and becomes relevant only at strong couplings.  

\subsection{Numerical simulation}

To validate the TLS error model, we numerically integrate the time-dependent Schrödinger equation corresponding to the Hamiltonian~(\ref{Eq:CohTLSModel-Def of H}). The qubit frequency is modulated as
\begin{align}
&\omega_q(t) = \omega_q + \delta_q (t) \;,\\
&\delta_q(t) = \frac{\delta_q}{2} \Big[1-\cos\Big(2\pi \frac{t}{\tau_p}\Big)\Big] \;,
\end{align}
where $\omega_q$ is the static qubit frequency, and $\delta_q$ and $\tau_p$ denote the modulation amplitude and pulse duration, respectively. We fix $\omega_q = 5$ GHz and vary $\delta_q$ and $\tau_p$ in the ranges $[0, 100]$ MHz and $[30, 100]$ ns. The TLS frequency $\omega_t$ is scanned from 4.9 GHz to 5.2 GHz, corresponding to a static TLS-qubit detuning of $\Delta_{tq} \in [-100, 200]$ MHz.

Figure~\ref{Fig:toy_tls_hypothesis_test} compares the numerical simulations with the predictions of the TLS error model. We perform two parameter scans at a fixed pulse duration of $\tau_p = 65$ ns: a weak-coupling scan [panel (a)] and a strong-coupling scan [panel (b)]. In the weak-coupling regime, with densely sampled values of $g_{qt} \in [0, 200]$ kHz, the numerically integrated population-decay error agrees remarkably well with the universal expression~(\ref{Eq:CohTLSModel-hypothesis}) across all control-pulse amplitudes. Notably, although the qubit-TLS population decay spectra differ significantly between pulse amplitudes (see inset), the error cross section remains consistent with the universal prediction. In contrast, the strong-coupling scan, extending up to $g_{qt} = 16$ MHz, indicates that the universal model remains accurate up to a few megahertz coupling, beyond which pulse-amplitude–dependent deviations become apparent.  

%%%%%%%%%%%%%%%%%% App: single-qubit X_theta gate %%%%%%
\section{Simulation model of a parasitic TLS on a single-qubit $X_{\theta}$ gate}
\label{App:XthetaSim}

Here, we outline the model used to study TLS-induced errors during a single-qubit $X_{\theta}$ gate as shown in Fig.~\ref{fig:numerical_tls_x_sim}. The gate Hamiltonian in the lab frame is written as
\begin{align}
\hat{H}_s(t) = \hat{H}_s + \hat{H}_d(t) \;,
\end{align}
where $\hat{H}_s$ describes a weakly anharmonic qubit, approximated as
\begin{align}
\hat{H}_s = \omega_{q} \hat{q}^{\dag}\hat{q} + \frac{a_q}{2}\hat{q}^{\dag}\hat{q}^{\dag}\hat{q}\hat{q} \;,
\label{Eq:XthetaSim-Def of Hs}
\end{align}
with qubit frequency $\omega_q$ and anharmonicity $a_q$. The gate is implemented via a microwave drive of the form	
\begin{align}
\hat{H}_d(t) = [\Omega_x (t) \cos(\omega_d t) +  \Omega_y (t) \sin(\omega_d t)] (\hat{q}+\hat{q}^{\dag}) \;,
\label{Eq:XthetaSim-Def of Hd(t)}
\end{align}
where $\Omega_{x}(t)$ and $\Omega_{y}(t)$ denote the in-phase and quadrature envelopes, respectively. Moreover, the impact of a parasitic TLS is simulated by incorporating an additional Hamiltonian with a transverse qubit–TLS interaction:
\begin{align}
\hat{H}_{\text{t}} = \omega_t \hat{s}_t^{+} \hat{s}_t^{-} - g_{qt} (\hat{q} - \hat{q}^{\dag}) (\hat{s}_t^{-} - \hat{s}_t^{+}) \;.
\label{Eq:XthetaSim-Def of Htls}
\end{align}

We adopt the commonly used truncated Gaussian pulse as the main control,
\begin{align}
\Omega_x(t) =
\begin{cases}
\Omega\frac{e^{-\frac{(t-\tau_r)^2}{2\sigma_r^2}}-e^{-\frac{\tau_r^2}{2\sigma_r^2}}}{1-e^{-\frac{\tau_r^2}{2\sigma_r^2}}}  \;, &0<t\leq \frac{\tau_p}{2}\\
\Omega \frac{e^{-\frac{[t-(\tau_p-\tau_r)]^2}{2\sigma_r^2}}-e^{-\frac{\tau_r^2}{2\sigma_r^2}}}{1-e^{-\frac{\tau_r^2}{2\sigma_r^2}}} \;, &\frac{\tau_p}{2}<t<\tau_p
\end{cases} \;,
\label{Eq:XthetaSim-Def of GaussPulse}
\end{align}
where $\Omega$, $\tau_p$, $\tau_r$, and $\sigma_r$ are the drive amplitude, pulse time, rise time, and the standard deviation, respectively. We adopt the common choice $\tau_p = 2\tau_r = 4\sigma_r$. Furthermore, we include a $Y$-quadrature DRAG correction \cite{motzoi2009simple, gambetta2011analytic, malekakhlagh2022mitigating} given by
\begin{align} 
\Omega_y(t) = -\frac{1}{\beta} \dot{\Omega}_x(t) \;.
\label{Eq:XthetaSim-Def of Y-DRAG}
\end{align}
The DRAG can be used to mitigate leakage to higher levels of the qubits, as well as $Z$ noise. In our simulation, we sweep the DRAG parameter to optimize the gate fidelity in the absence of a TLS (see Appendix~\ref{App:AvgXthetaErr}). 

To simplify and accelerate the simulation, we transform to the drive rotating frame with $\omega_d = \omega_q$, yielding the rotating-frame (RF) Hamiltonian,
\begin{align}
\begin{split}
\hat{H}_{\text{rf}}(t) & = \frac{a_q}{2}\hat{q}^{\dag}\hat{q}^{\dag}\hat{q}\hat{q} + \Delta_{tq} \hat{s}_t^{+} \hat{s}_t^{-} + g_{qt} (\hat{q} \hat{s}_t^{+} + \hat{q}^{\dag} \hat{s}_t^{-}) \\
& + \frac{\Omega_x(t)}{2}(\hat{q}+\hat{q}^{\dag}) -i\frac{\Omega_y(t)}{2}(\hat{q}-\hat{q}^{\dag}) \;,
\end{split}
\label{Eq:XthetaSim-Def of Hrf}
\end{align}
where $\Delta_{tq}$ is the TLS-qubit detuning. The numerical results in Fig.~\ref{fig:numerical_tls_x_sim} of the main text are obtained by simulating the above RF Hamiltonian using Qiskit Dynamics \cite{puzzuoli2023qiskit}. 

%%%%%%%%%%%%%%%%%%%%%%%%%%%%%%%%%%%%%%%%%%%%%%%%%%%%%%%%

%%%%%%%%%%%%%%%%%% App: avg coh error for Xtheta %%%%%%
\section{Computing TLS-induced $X_{\theta}$ gate error}
\label{App:AvgXthetaErr}

Here, we outline the procedure for computing the $X_{\theta}$ gate error and isolating TLS-induced contributions. We numerically solve the Schr\"odinger equation for the rotating-frame Hamiltonian~(\ref{Eq:XthetaSim-Def of Hrf}), propagate the time-evolution operator  $\hat{U}(\tau_g,0)$ over the pulse duration $\tau_g$ starting from the two computational eigenstates, and project onto the computational basis to obtain the effective $2\times 2$ operation $\hat{U}_g$. The computational subspace is defined with the TLS initialized in its ground state and the qubit–TLS coupling set to zero.
 
We define the ideal family of $X_{\theta}$ gates as
\begin{align}
\begin{split}
\hat{U}_i(\theta,\phi_l,\phi_r) & = \hat{R}_z(\phi_l) \hat{R}_x(\theta) \hat{R}_z(\phi_r) \\
& = e^{-i\frac{\phi_l}{2}\hat{Z}}e^{-i\frac{\theta}{2}\hat{X}} e^{-i\frac{\phi_r}{2}\hat{Z}} \;,
\end{split}
\label{Eq:AvgXthetaErr-Def of Ui}
\end{align}
which includes arbitrary single-qubit $Z$ rotations with angles $\phi_l$ and $\phi_r$. The gate fidelity~\cite{pedersen2007fidelity} is computed between the numerically implemented gate $\hat{U}_g$ and the ideal gate $\hat{U}_i$ of Eq.~(\ref{Eq:AvgXthetaErr-Def of Ui}) as 
\begin{align}
F(\hat{U}_g, \hat{U}_i) \equiv \frac{\Tr\left(\hat{U}_g\hat{U}_g^{\dag}\right)}{d(d+1)} + \frac{\left|\Tr\left(\hat{U}_g^{\dag}\hat{U}_i\right)\right|^2}{d(d+1)} \;,
\label{Eq:AvgXthetaErr-Def of F_avg}
\end{align}
for $d=2$. Single-qubit phases $\phi_l$ and $\phi_r$ are set to maximize the fidelity in the absence of a TLS:
\begin{align}
\phi_l = \frac{1}{2} (\phi_{1,1}-\phi_{0,0}-\phi_{0,1}+\phi_{1,0}) \;, \\
\phi_r = \frac{1}{2} (\phi_{1,1}-\phi_{0,0}+\phi_{0,1}-\phi_{1,0}) \;,
\end{align}
where $\phi_{m,n} \equiv \text{angle}(\hat{U}_{g,m,n})|_{g_{qt}=0}$ are the phases of the matrix elements of $\hat{U}_g$.

Accordingly, the gate error is defined as 
\begin{align}
E(\hat{U}_g, \hat{U}_i) = 1-F(\hat{U}_g, \hat{U}_i). 
\end{align}
Because our focus is on the TLS-induced error, we remove any intrinsic (non-TLS) contribution by subtracting the error computed at zero qubit–TLS coupling:
\begin{align}
E_{\text{t}} \equiv E(\hat{U}_g, \hat{U}_i) - E(\hat{U}_g, \hat{U}_i)\big|_{g_{qt}=0} \;.
\label{Eq:AvgXthetaErr-def of E_tls}
\end{align} 
Under the weak-error assumption, error contributions combine additively. Therefore, Eq.~(\ref{Eq:AvgXthetaErr-def of E_tls}) quantifies the TLS-induced component alone, including both population decay and phase shift contributions.
%%%%%%%%%%%%%%%%%%%%%%%%%%%%%%%%%%%%%%%%%%%%%%%%%%%%%%%%

%%%%%%%%%%%%%%%%%%%%%%%%%%%%%%%%%%%%%%%%%%%%%%%%
\begin{figure*}[t]
\centering
\begin{minipage}[t]{0.23\textwidth}\centering
  \includegraphics[width=\linewidth]{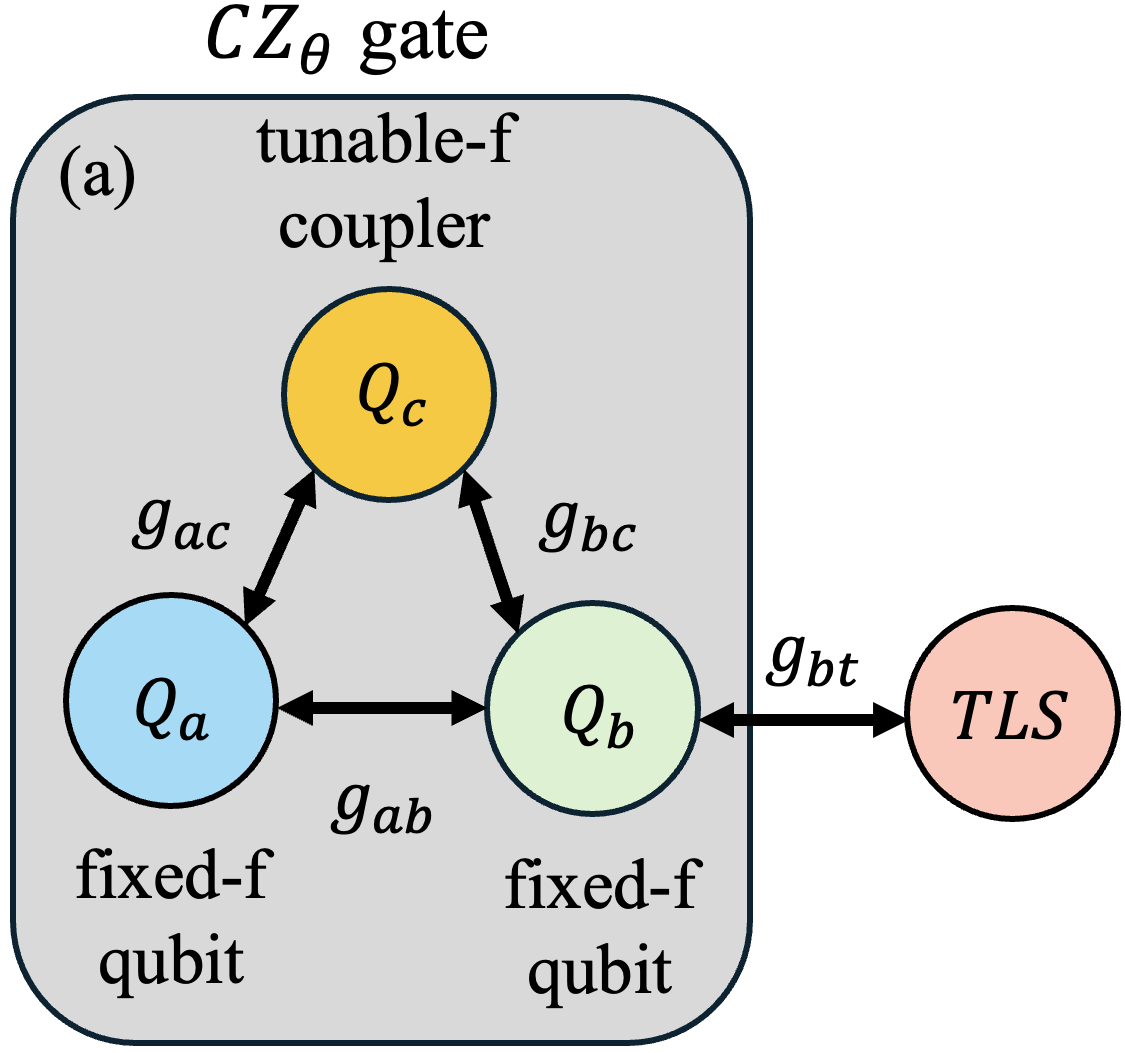}
\end{minipage}
\begin{minipage}[t]{0.37\textwidth}\centering
  \includegraphics[width=\linewidth]{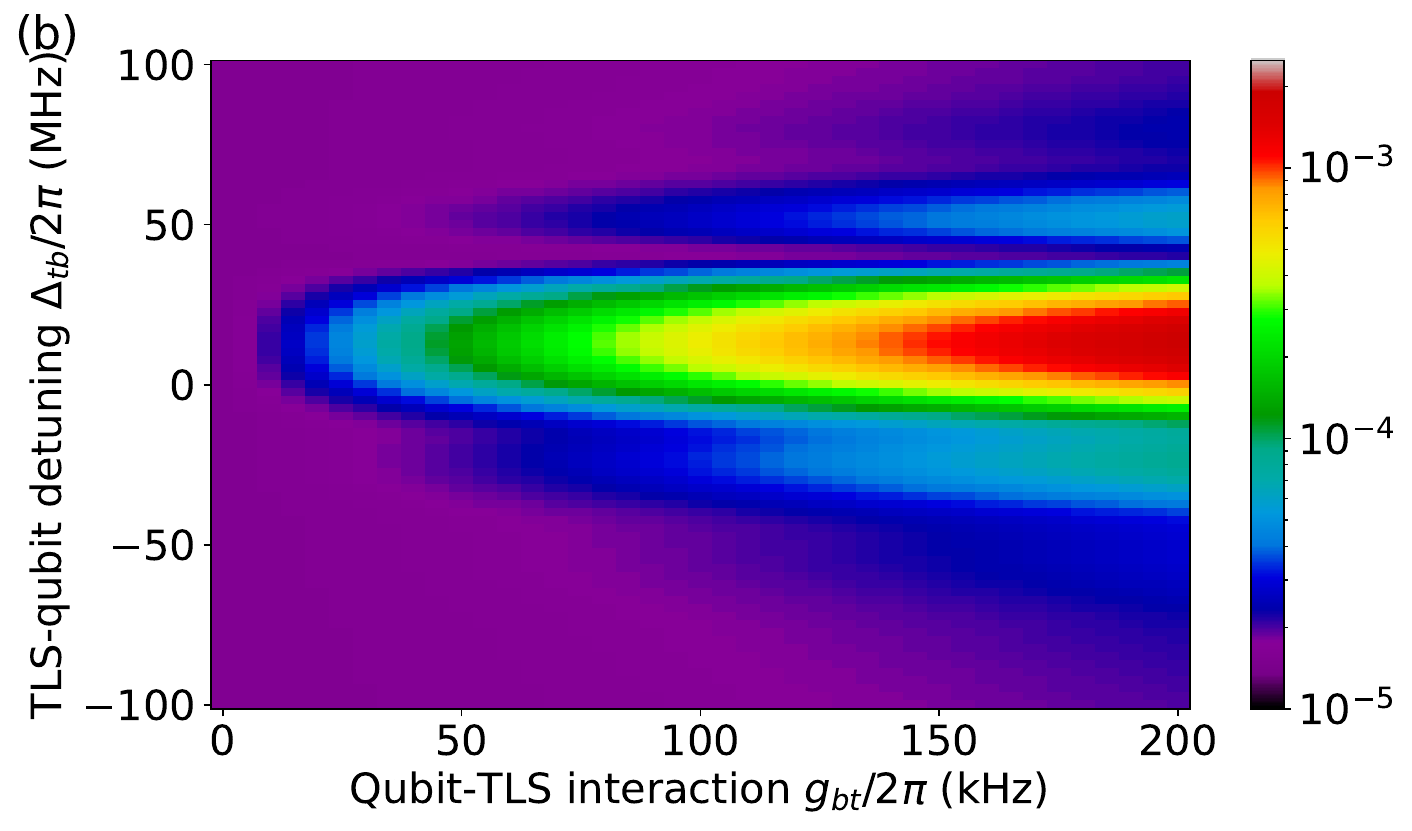}
\end{minipage}
\begin{minipage}[t]{0.37\textwidth}\centering
  \includegraphics[width=\linewidth]{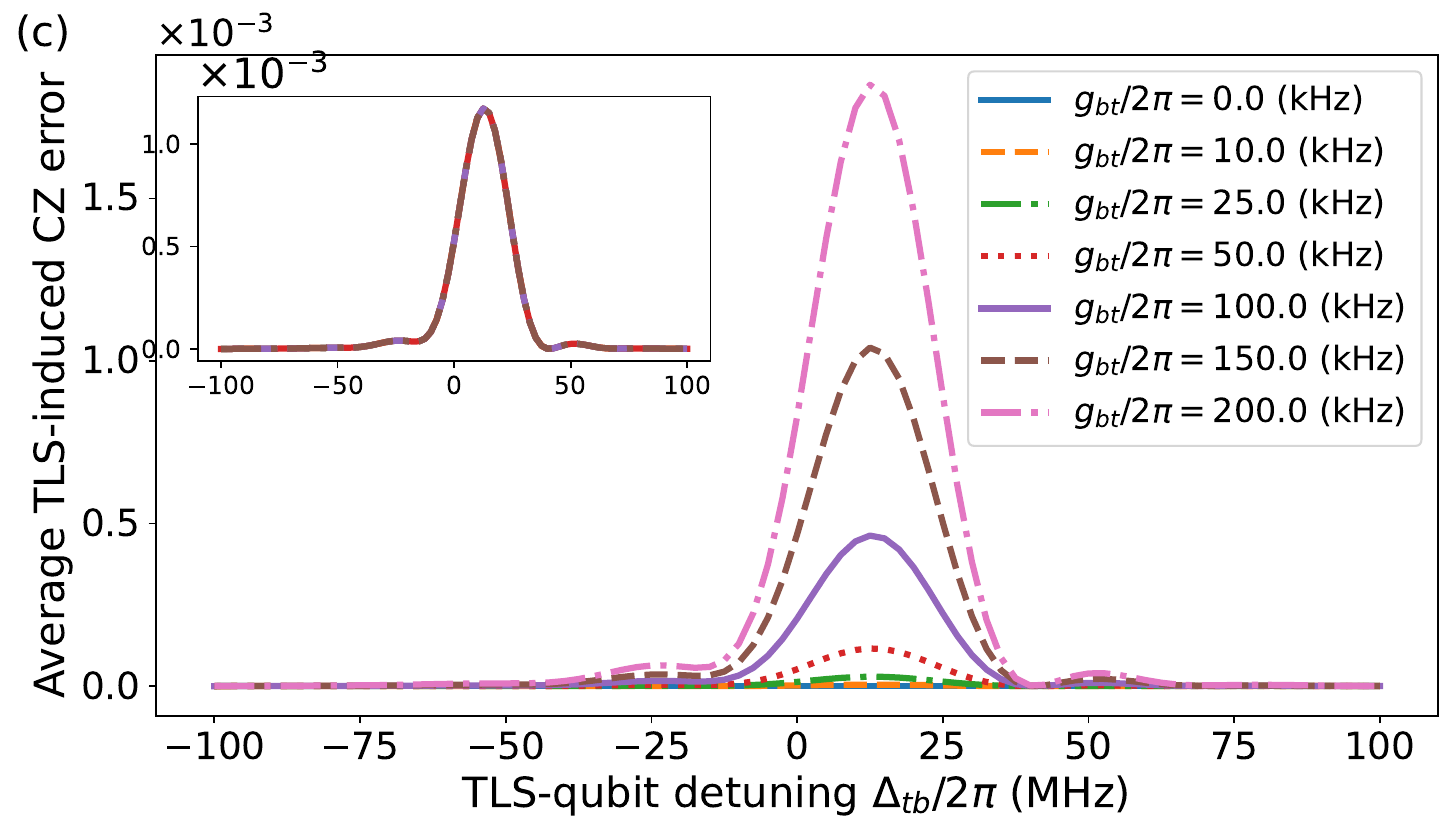}
\end{minipage}

\vspace{0.6em}

\begin{minipage}[t]{0.23\textwidth}\centering
  \includegraphics[width=\linewidth]{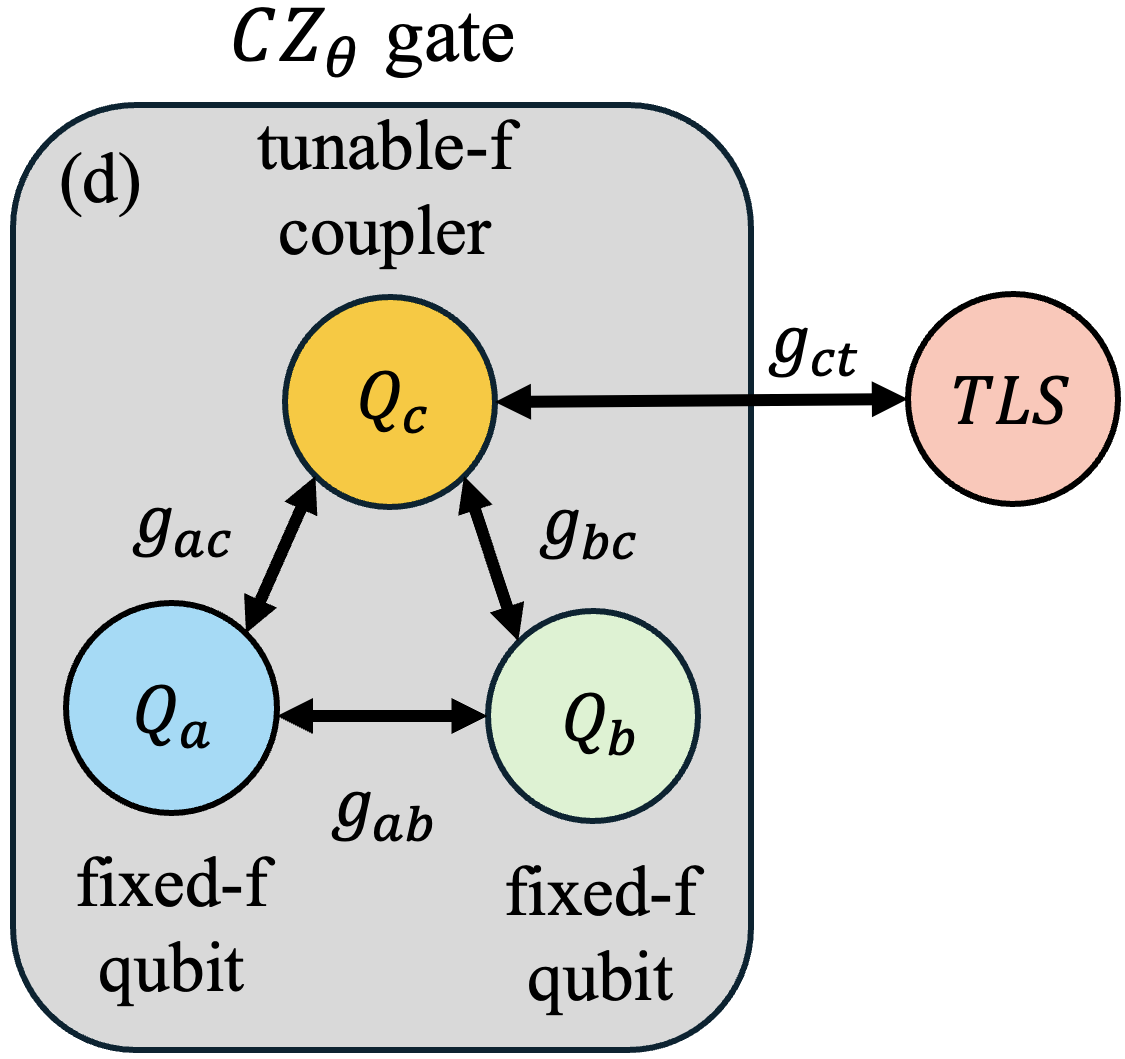}
\end{minipage}
\begin{minipage}[t]{0.37\textwidth}\centering
  \includegraphics[width=\linewidth]{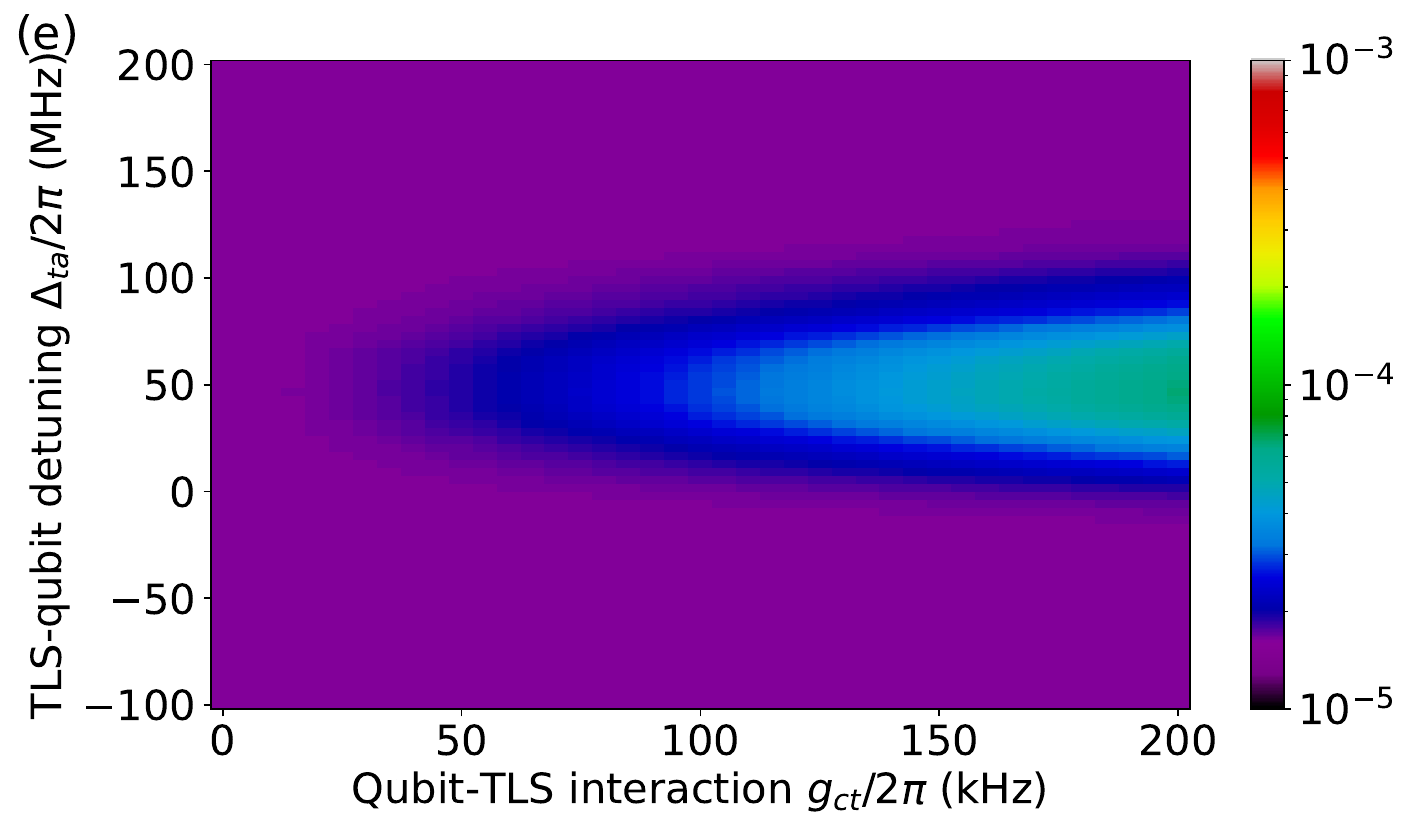}
\end{minipage}
\begin{minipage}[t]{0.37\textwidth}\centering
  \includegraphics[width=\linewidth]{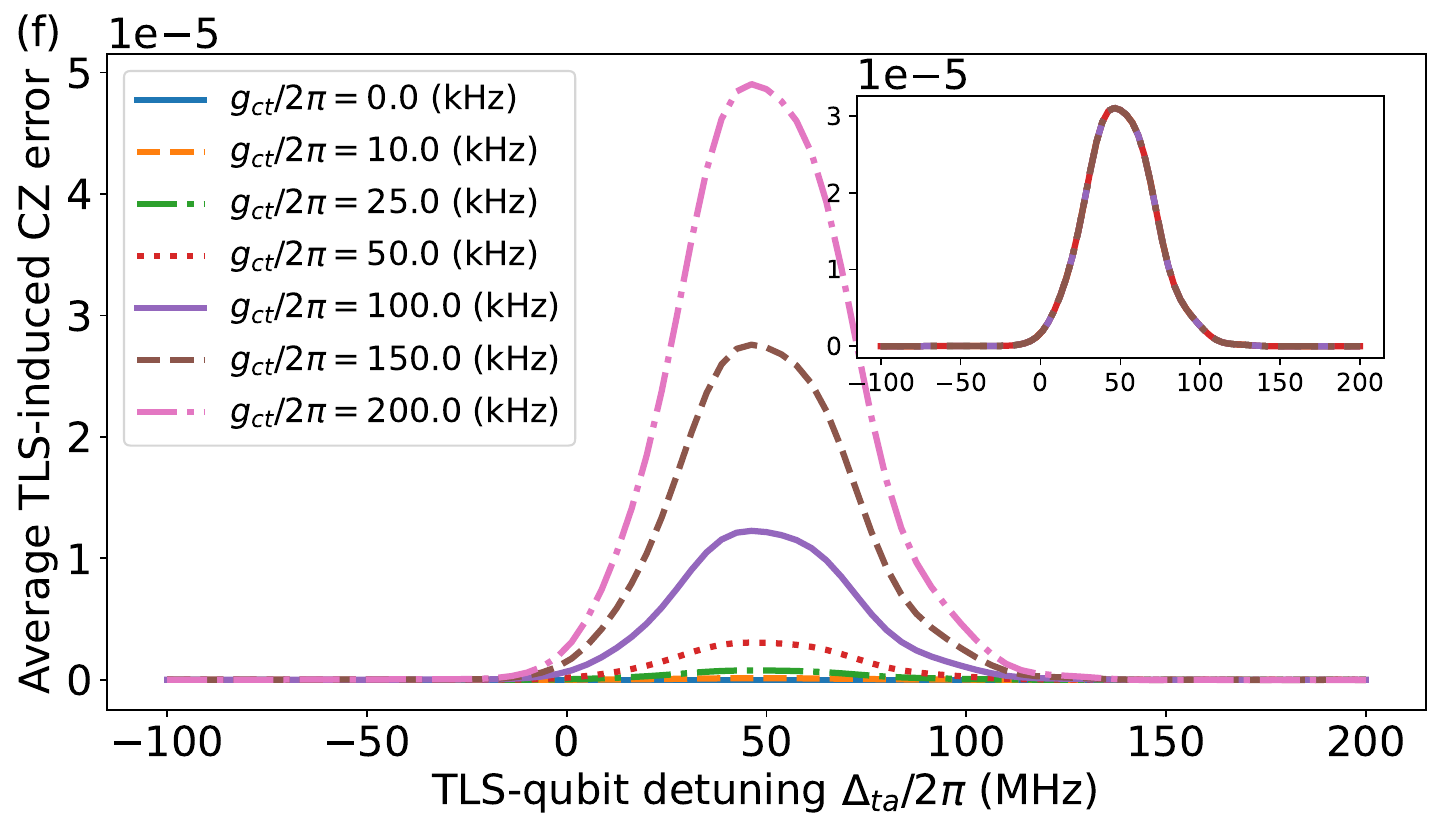}
\end{minipage}

\caption{Numerical simulation of TLS-induced error on a two-qubit CZ gate in a similar format as Fig.~\ref{fig:numerical_tls_cz_sim} of the main text: (a) System schematics with a TLS coupled to the higher-frequency qubit $Q_b$. (b) CZ error as a function of qubit-TLS coupling $g_{bt}$ and detuning $\Delta_{tb}$, optimized over the pulse amplitude, for a gate time of $\tau_g = 65$ ns. (c) A $g_{bt}^2$ scaling is observed for the TLS-induced error, where we subtract the baseline error due to other intrinsic gate error mechanisms. (d)--(f) Results for the case of a TLS on the coupler presented in the same format as the top row. Here, the TLS frequency is scanned around the lower-frequency qubit $Q_a$.}
\label{Fig:TLSQbQc}
\end{figure*}
%%%%%%%%%%%%%%%%%%%%%%%%%%%%%%%%%%%%%%%%%%%%%%%%

%%%%%%%%%%%%%%%%%% App: Two-qubit CPhase gate model %%%%
\section{Simulation model of a parasitic TLS on a two-qubit CPhase gate}
\label{App:CPhaseSim}

We model the CPhase gate using two fixed-frequency qubits, $a$ and $b$, that are coupled both directly and through a shared tunable coupler $c$. Each mode is treated as a weakly anharmonic Duffing oscillator, with system Hamiltonian \cite{yan2018tunable, collodo2020implementation, xu2020high, li2020tunable, stehlik2021tunable, chu2021coupler}
\begin{align}
\begin{split}
\hat{H}_{s} (t) &= \sum\limits_{q= a,b} \left[ \omega_q \hat{q}^{\dag}\hat{q} +\frac{a_q}{2}\hat{q}^{\dag}\hat{q}^{\dag}\hat{q}\hat{q}\right] \\
& + \omega_c(t) \hat{c}^{\dag}\hat{c} +\frac{a_c}{2}\hat{c}^{\dag}\hat{c}^{\dag}\hat{c}\hat{c} \\
& - \sum\limits_{q=a,b} g_{qc}(t) (\hat{q} - \hat{q}^{\dag}) (\hat{c} - \hat{c}^{\dag}) \\
& - g_{ab} (\hat{a} - \hat{a}^{\dag}) (\hat{b} - \hat{b}^{\dag}) \;,
\color{black}
\end{split}
\label{Eq:CPhaseModel-Hs(t)}
\end{align}
with $\omega_j$, $a_j$ and $g_{jk}$ denoting the oscillator frequency, anharmonicity, and the corresponding pairwise coupling strengths, respectively. To analyze the impact of a parasitic TLS, we augment Eq.~(\ref{Eq:CPhaseModel-Hs(t)}) with   
\begin{align}
\hat{H}_{\text{t}} = \omega_t \hat{s}_t^{+}\hat{s}_t^{-} - g_{jt} (\hat{j} - \hat{j}^{\dag}) (\hat{s}_t^{-} - \hat{s}_t^{+}) \;, \quad 
\label{Eq:CPhaseModel-Htls}
\end{align}
and consider three cases in which the TLS couples to qubit $a$, qubit $b$, or the coupler $c$, with coupling strength $g_{jt}$ for $j \in \{a,b,c\}$.
 
We consider a CPhase gate implementation following Refs.~\cite{yan2018tunable, stehlik2021tunable}, using which we quantify TLS-induced gate error, and test the TLS error model. Destructive interference between the direct and effective coupler-mediated paths creates regions of weak qubit-qubit $ZZ$ interaction that define the off state. The CPhase gate is then executed quasi-adiabatically by sweeping the coupler frequency from this off point to a regime of large $ZZ$ and back as $\omega_{c}(t) = \omega_{c,\text{off}}+\delta \omega_c(t)$. Moreover, we account for the frequency dependence of the qubit-coupler interaction as $g_{jc}(t) \equiv g_{jc,\text{off}} \sqrt{\omega_{c}(t)/\omega_{c,\text{off}}}$. The gate parameters are chosen to be similar to those of Ref.~\cite{stehlik2021tunable}.
%%%%%%%%%%%%%%%%%%%%%%%%%%%%%%%%%%%%%%%%%%%%%%%%%%%%%%%%

%%%%%%%%%%%%%%%%% App: avg coh error for CPhase %%%%%%%%%%%
\section{Computing TLS-induced $CZ_{\theta}$ gate error}
\label{App:AvgCPhaseErr}

In this section, we outline a procedure analogous to Appendix~\ref{App:AvgXthetaErr} for computing the $CZ_{\theta}$ gate fidelity and error. Figures~\ref{fig:numerical_tls_cz_sim}--\ref{fig:hypothesis_test} of the main text are obtained accordingly. 

We numerically solve the Schr\"odinger equation for the overall Hamiltonian~(\ref{Eq:CPhaseModel-Hs(t)}) including the TLS term~(\ref{Eq:CPhaseModel-Htls}), propagate the time-evolution operator $\hat{U}(\tau_g,0)$ over the gate duration $\tau_g$ starting from the four computational eigenstates, and project onto the computational basis to obtain the effective $4\times4$ operation $\hat{U}_g$. The computational subspace is defined with the coupler in its ground state, at the off position, and with TLS hybridization turned off.

Because the gate induces Stark shifts on the data qubits, which in practice can be compensated using (virtual) $Z$ gates~\cite{mckay2017efficient}, we take the ideal operation to be a $CZ_{\theta}$ gate up to arbitrary single-qubit phase shifts as:      
\begin{align}
\begin{split}
\hat{U}_i & \equiv \hat{R}_{ZI}(\phi_a) \hat{R}_{IZ}(\phi_b) \hat{R}_{ZZ}\left(\theta \right) \\
& = e^{-i\frac{\phi_a}{2}\hat{Z}\hat{I}} e^{-i\frac{\phi_b}{2}\hat{I}\hat{Z}} e^{-i\frac{\theta}{2}\hat{Z}\hat{Z}} \;.
\label{Eq:AvgCPhaseErr-def of Ui}
\end{split}
\end{align}
The single-qubit phases in Eq.~(\ref{Eq:AvgCPhaseErr-def of Ui}) should be set to maximize the fidelity in the absence of the TLS ($g_{jt}=0$). This results in the solutions
\begin{subequations}
\begin{align}
\phi_{a} = \frac{1}{2} (\phi_{11,11}-\phi_{00,00}-\phi_{01,01}+\phi_{10,10}) \;,\\
\phi_{b} = \frac{1}{2} (\phi_{11,11}-\phi_{00,00}+\phi_{01,01}-\phi_{10,10}) \;,
\end{align}
where $\phi_{mn,mn} \equiv \text{angle}\left(\bra{\Psi_{m_a,n_b,0_c}^{\text{(off)}}}\hat{U}_g\ket{\Psi_{m_a,n_b,0_c}^{\text{(off)}}}\right)\Big|_{g_{jt}=0}$ are the phases of the diagonal elements of $\hat{U}_g$.
\end{subequations}

The $CZ_{\theta}$ gate fidelity, and the TLS-induced error, are computed using the same expressions~(\ref{Eq:AvgXthetaErr-Def of F_avg})--(\ref{Eq:AvgXthetaErr-def of E_tls}) as in the single-qubit case but for $d=4$.

%%%%%%%%%%%%%%%%%%%%%%%%%%%%%%%%%%%%%%%%%%%%%%%%%%%%%%%%

%%%%%%%%%%%%%%%%% App: TLS on qubit b & coupler %%%%%%%%
\section{TLS on high-frequency qubit and coupler}
\label{App:TLSQbQc}
Here, we provide numerical simulation results for the cases where a TLS is on either the higher-frequency qubit $Q_b$ or on the coupler $Q_c$. The simulation procedure follows the methodology described in Appendices~\ref{App:CPhaseSim} and~\ref{App:AvgCPhaseErr}, with parameter scans analogous to those in Fig.~\ref{fig:numerical_tls_cz_sim} of the main text. The coupler frequency is tuned such that, in the absence of a TLS, the operation implements a CZ gate for $\tau_g=65$ ns. For each configuration, we sweep the qubit–TLS coupling strength over the range $[0,200]$~kHz and vary the TLS frequency within a few hundred megahertz around the corresponding qubit frequency. In the case of a TLS coupled to the coupler, the dominant error occurs when the TLS is near resonance with the qubits rather than the coupler; therefore, we scan the TLS frequency around that of the lower-frequency qubit $Q_a$.

Figure~\ref{Fig:TLSQbQc} summarizes simulations for a TLS coupled to the higher-frequency qubit $Q_b$ (top row) and to the coupler $Q_c$ (bottom row). Under the weak-error regime, error mechanisms intrinsic to the gate and TLS-induced errors add up as observed in the middle color plots. We subtract the baseline gate error, following the recipe given in Appendix~\ref{App:AvgCPhaseErr}, and show TLS-induced errors in the right column. Importantly, the TLS-induced gate error demonstrates a $g^2$ scaling in agreement with the leading-order universal behavior. A comparison of the data presented here, along with those for TLS on the lower-frequency qubit $Q_a$, is shown in Fig.~\ref{fig:3tlscases_comparison} of the main text. 
%%%%%%%%%%%%%%%%%%%%%%%%%%%%%%%%%%%%%%%%%%%%%%%%%%%%%%%%

\section{Universality under a many-TLS model}
\label{App:ManyTLSModel}

In this note, we extend the universal error model to a qubit interacting with multiple TLSs. As an illustrative example, let us consider a generalization of the canonical model of Appendix~\ref{App:CohTLSModel} to a qubit coupled to two TLSs, represented in the single-excitation subspace by
\begin{align}
\hat{H}_{1e}(t)  = \begin{bmatrix}
0  & g_{qt_1} & g_{qt_2}\\
g_{qt_1} & \Delta_{t_1q}(t) & 0 \\
g_{qt_2} & 0 & \Delta_{t_2q}(t)
\end{bmatrix} \;,
\label{Eq:ManyTLSModel-Def o H_1e(t)}
\end{align}
where $g_{qt_j}$ and $\Delta_{t_jq}(t)$ are the corresponding TLS-qubit coupling and time-dependent detuning for the TLS indexed as $j=1, \ 2$. 

The transition probabilities can be described more effectively in the interaction frame defined by the diagonal part of Hamiltonian~(\ref{Eq:ManyTLSModel-Def o H_1e(t)})
\begin{align}
\begin{split}
\hat{H}_{1e,I}(t)  &\equiv  \hat{U}_{\text{diag}}^{\dag}(t)\hat{H}_{1e}(t)\hat{U}_{\text{diag}}(t) - i \hat{U}_{\text{diag}}^{\dag}(t)\dot{\hat{U}}_{\text{diag}}(t)\\
& = \begin{bmatrix}
0  & g_{qt_1,I}(t) & g_{qt_2,I}(t)\\
g_{qt_1,I}^*(t) & 0 & 0 \\
g_{qt_2,I}^*(t) & 0 & 0
\end{bmatrix} \;,
\end{split}
\label{Eq:ManyTLSModel-Def o H_1e,I(t)}
\end{align}
where $\hat{U}_{\text{diag}}(t)\equiv \exp[-i\int_{0}^{t} dt' \, \hat{H}_{1e,\text{diag}}(t')]$ with $\hat{H}_{1e,\text{diag}}(t)\equiv \text{diag}[0,\Delta_{t_1q}(t),\Delta_{t_2q}(t)]$. In this frame, the qubit-TLS coupling transforms to
\begin{align}
\begin{split}
g_{qt_j,I}(t) & = g_{qt_j}e^{-i \int_{0}^{t} dt' \Delta_{t_jq}(t')}  \\
& = g_{qt_j}e^{-i [\Delta_{t_jq} t + \phi_{t_jq}(t)]}\;, \quad j = 1, 2
\end{split}
\label{Eq:ManyTLSModel-Def o g_qt,I(t)}
\end{align}
where $\Delta_{t_jq}(t) = \Delta_{t_jq} + \delta_{t_jq}(t)$ and $\phi_{t_{j}q}(t)\equiv \int_{0}^{t}dt'\, \delta_{t_jq}(t')$ similar to the single-TLS analysis in Appendix~\ref{App:CohTLSModel}.2.

The qubit–TLS transition probabilities can be evaluated following the Dyson series \cite{dyson1949radiation, puzzuoli2023algorithms, malekakhlagh2025efficient}
\begin{align}
\begin{split}
\hat{U}_{1e,I}(\tau_g,0) & = e^{-i\hat{G}_I(\tau_g,0)} \\
& = \hat{I} - i\hat{G}_I^{(1)}(\tau_g,0) + \cdots \;,
\label{Eq:ManyTLSModel-U_(1e,I) expansion}
\end{split}
\end{align}
where the first-order generator is given by the time integral of $\hat{H}_{1e,I}(t)$ in Eq.~(\ref{Eq:ManyTLSModel-Def o H_1e,I(t)}):
\begin{align}
\hat{G}_I^{(1)}(\tau_g,0)  = \int_{0}^{\tau_g} dt' \hat{H}_{1e,I}(t') \;.
\label{Eq:ManyTLSModel-Def o G^(1)}
\end{align}
The qubit-TLS transition probabilities are obtained from Eqs.~(\ref{Eq:ManyTLSModel-U_(1e,I) expansion})--(\ref{Eq:ManyTLSModel-Def o G^(1)}) as
\begin{align}
\begin{split}
p_{q\leftrightarrow t_j} &= \left|\bra{1_q} \hat{U}_{1e,I}(\tau_g,0)\ket{1_{t_j}}\right|^2\\
&= \left|\bra{1_q}-i\hat{G}_I^{(1)}(\tau_g,0)\ket{1_{t_j}}\right|^2 + O(g_{qt_j}^4\tau_g^4) \\
&= \left|\int_{0}^{\tau_g} dt' g_{qt_j}e^{-i [\Delta_{t_jq}t'+\phi_{t_jq}(t')]}\right|^2 +  O(g_{q t_j}^4\tau_g^4) \;.
\end{split}
\label{Eq:ManyTLSModel-p_(t<>q)}
\end{align}
The leading-order expression in Eq.~(\ref{Eq:ManyTLSModel-p_(t<>q)}) takes the same form as Eq.~(\ref{Eq:CohTLSModel-p_(t<>q)}) from the single-TLS analysis. Likewise, the universal error model can be derived by following the same steps outlined in Eq.~(\ref{Eq:CohTLSModel-universal error}).

In summary, to leading order in perturbation, excitation swap from the qubit to each TLS occurs independently, and integrating over the respective TLS-qubit detunings reproduces the universal error model. Hence, the analysis naturally generalizes to an arbitrary number of TLSs at leading order. This leading-order superposition offers a practical foundation for developing many-TLS error models.

%%%%%%%%%%%%%%%%%%%%%%%%%%%%% App: Role of TLS relaxation %%%%%%%%%%%%%%%%%
\section{Role of TLS relaxation and pure dephasing}
\label{App:TLSDeph}

%%%%%%%%%%%%% Fig: role_of_tls_deph %%%%%%%%%%%%%%%%%%%%%%%%%%%%%%%%%%%%%%%
\begin{figure*}
\centering
\includegraphics[scale=0.340]{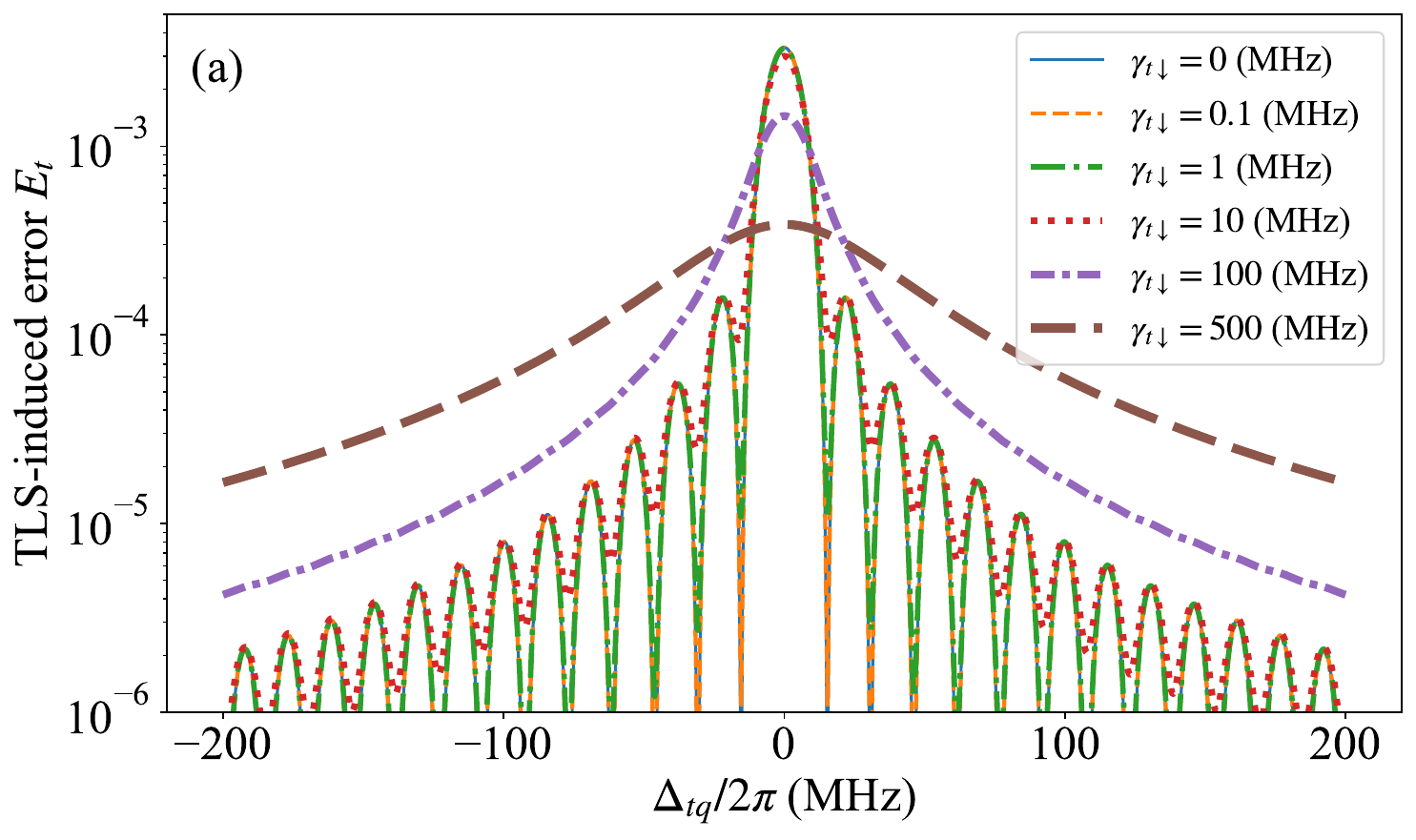}
\includegraphics[scale=0.340]{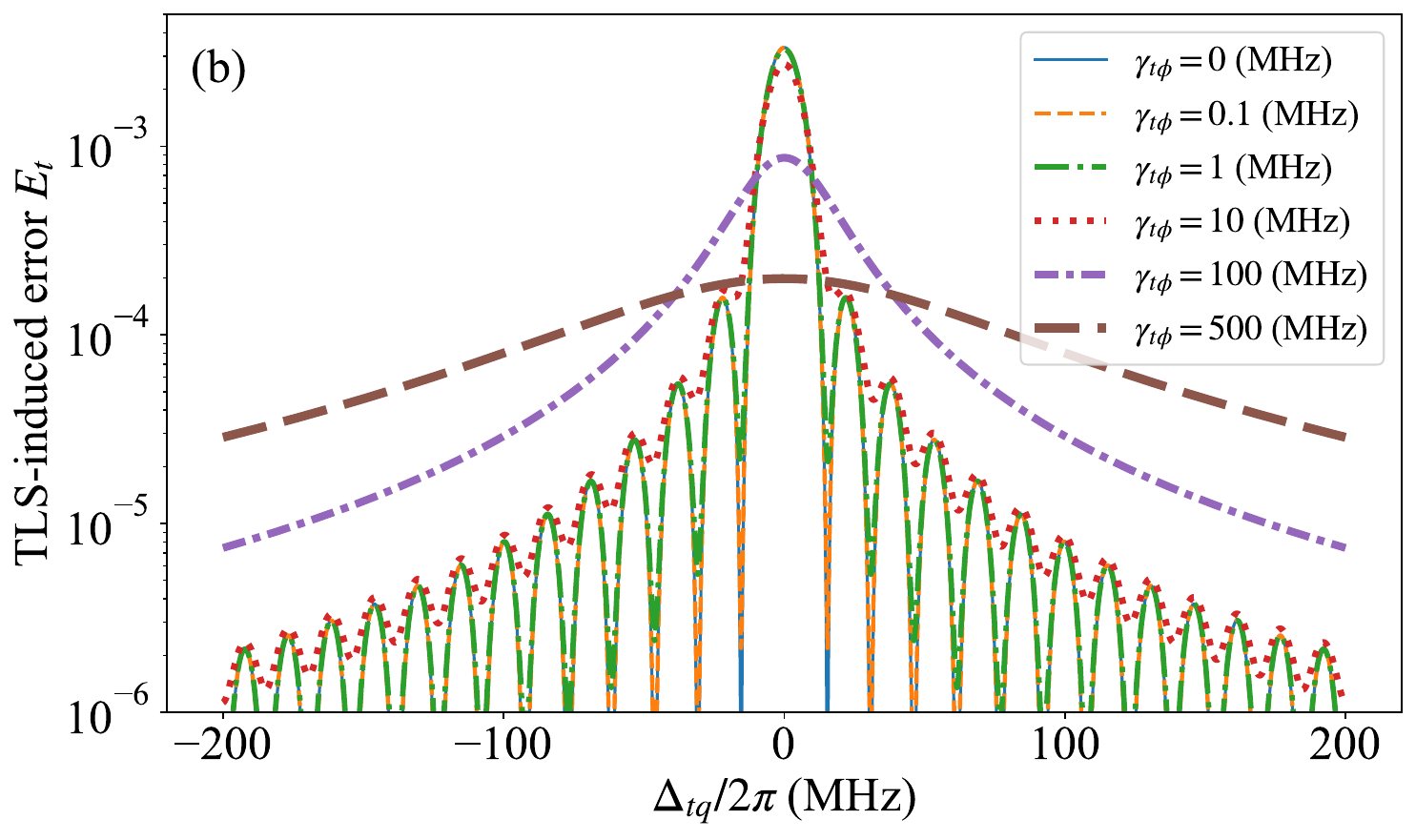}
\caption{TLS-induced error $E_t$ in the presence of TLS relaxation and pure dephasing described by Eq.~(\ref{Eq:TLSDeph-lindblad}). The plots show the result in Eq.~\eqref{Eq:TLSDeph-loss_g2} for fixed $g_{qt}/2\pi=200$ kHz, and $\tau_g=65$ ns, and for various (a) TLS relaxation rates, and (b) TLS dephasing rates.}
\label{Fig:role_of_tls_deph}
\end{figure*}
%%%%%%%%%%%%%%%%%%%%%%%%%%%%%%%%%%%%%%%%%%%%%%%%%%%%%%%%%%%%%%%%%%%%%%%%%%

In this Appendix, we investigate the role of TLS relaxation and pure dephasing by modeling the coupled qubit--TLS dynamics with a Lindblad master equation. We show that the universal TLS error model derived for Hamiltonian (unitary) dynamics remains valid under the open-system evolution. Importantly, we find that the error distribution over TLS frequencies is broadened according to the \textit{overall} dephasing rate of the TLS, while the error cross section remains invariant (Fig.~\ref{Fig:role_of_tls_deph}).

Consider an idle qubit coupled to a lossy TLS defect as an extension of the time-independent model of Appendix~\ref{SubApp:CohTLSModel-TimeIndep}. We model the evolution via the Lindblad equation
\begin{align}
\dot{\hat{\rho}}(t) = -i\left[\hat{H}_s,\hat{\rho}(t)\right] + \gamma_{t\downarrow} \mathcal{D}[\hat{s}_t^{-}] \rho(t) + \frac{\gamma_{t\phi}}{2} \mathcal{D}[\hat{Z}_t] \rho(t)\;,
\label{Eq:TLSDeph-lindblad}
\end{align}
with the Hamiltonian in the rotating-frame of the qubit frequency as 
\begin{align}
\hat{H}_s = \Delta_{tq}\,\hat{s}_t^{+}\hat{s}_t^{-} + g_{qt}\left(\hat{s}_q^+\hat{s}_t^{-}+\hat{s}_q^-\hat{s}_t^{+}\right) \;,
\label{Eq:TLSDeph-H_idle}
\end{align}
with TLS energy relaxation rate $\gamma_{t\downarrow}$ (i.e. $T_{t1}=1/\gamma_{t\downarrow}$), TLS pure dephasing $\gamma_{t\phi}$ (i.e. $T_{t2\phi}=1/\gamma_{t\phi}$), and corresponding dissipators: 
\begin{align}
& \mathcal{D}[\hat{s}_t^{-}] (\bullet) \equiv \left(\hat{s}_t^{-}\bullet\hat{s}_t^{+} -\frac{1}{2}\left\{\hat{s}_t^{+}\hat{s}_t^{-},\bullet\right\} \right) \;, \\
& \mathcal{D}[\hat{Z}_t] (\bullet) \equiv \left(\hat{Z}_t\bullet\hat{Z}_t -\bullet\right) \;.
\label{Eq:TLSDeph-Def of D}
\end{align}

We follow the common method of converting to a linear ODE in Liouville space through the vectorization map $|\rho\rangle\!\rangle=\mathrm{vec}(\rho)$ via stacking the rows of
$\rho$ into a single vector. Then, arbitrary left- and right-acting operators $A$ and $B$ map as $ A\rho\rightarrow(A\otimes I)\,|\rho\rangle\!\rangle$ and $\rho B \rightarrow (I\otimes B^{T})\,|\rho\rangle\!\rangle$, respectively \cite{malekakhlagh2022time}.
Equation~\eqref{Eq:TLSDeph-lindblad} then becomes
$|\dot{\rho}(t)\rangle\!\rangle=\mathcal{L}\,|\rho(t)\rangle\!\rangle,$
with the Liouvillian superoperator 
\begin{align}
\begin{split}
\mathcal{L} & =-i\left(H_s\otimes I-I\otimes H_s^{T}\right) \\
&+\gamma_{t\downarrow}\Big(s_t^{-}\otimes(s_t^{+})^{T}-\frac{1}{2}s_t^{+}s_t^{-}\otimes I -\frac{1}{2}I\otimes(s_t^{+}s_t^{-})^{T} \Big) \\
&+\frac{\gamma_{t\phi}}{2}\Big(Z_t\otimes Z_t^{T}-I\otimes I \Big) \;.
\end{split}
\label{Eq:TLSDeph-liouvillian}
\end{align}
The formal solution at the end of the idle (gate) interval $\tau_g$ is
\begin{align}
|\rho(\tau_g)\rangle\!\rangle =e^{\mathcal{L} \tau_g}\,|\rho(0)\rangle\!\rangle.
\label{Eq:TLSDeph-soln}
\end{align}
We compute the resulting time-evolution superoperator up to second order in the coupling strength $g_{qt}$ using Lindblad-Dyson perturbative expansion \cite{malekakhlagh2025efficient}, and extract the relevant transition/survival probabilities.

To characterize TLS-induced error, we initialize the system in density states $\hat{\rho}(0)=\{|0_q0_t\rangle\langle 0_q0_t|, |1_q0_t\rangle\langle 1_q0_t|\}$ and average the corresponding error. Under this idle toy model, the ground state $|0_q0_t\rangle$ is unaffected, so the \emph{average} error is
\begin{align}
E_t \equiv \frac{1}{2}\left(1-p_{q\leftrightarrow q}\right) + O(g_{qt}^4\tau_g^4).
\label{Eq:TLSDeph-avg_error_def}
\end{align}
where $p_{q\leftrightarrow q}$ denotes the probability that the qubit starts in $|1_q0_t\rangle\langle 1_q0_t|$
and is found in the same state after time $\tau_g$. This excitation-loss measure includes population that remains in the TLS and population that has already decayed through it.

We compute the TLS-induced error $E_t$ following Eqs.~\eqref{Eq:TLSDeph-liouvillian}--\eqref{Eq:TLSDeph-avg_error_def} using Mathematica \cite{wolfram2003mathematica, mathematica}. Expanding the resulting expression perturbatively in the coupling strength we find:
\begin{align}
\begin{split}
E_t = \frac{g_{qt}^2}{2} \Big[ & \frac{e^{-(\gamma_{t2}-i\Delta_{tq})\tau_g}-1}{(\gamma_{t2}-i\Delta_{tq})^2}
+\frac{e^{-(\gamma_{t2}+i\Delta_{tq})\tau_g}-1}{(\gamma_{t2}+i\Delta_{tq})^2} \\
& +\frac{\tau_g}{\gamma_{t2}-i\Delta_{tq}} +\frac{\tau_g}{\gamma_{t2}+i\Delta_{tq}} \Big] + O(g_{qt}^4\tau_g^4)\;,
\end{split}
\label{Eq:TLSDeph-loss_g2}
\end{align}
where $\gamma_{t2}$ is the overall dephasing rate defined as
\begin{align}
\gamma_{t2} \equiv \gamma_{t\phi} + \frac{\gamma_{t\downarrow}}{2} \;.
\end{align}
Figure~\ref{Fig:role_of_tls_deph} illustrates how the TLS-induced error $E_t$ depends on TLS relaxation and pure dephasing, showing broadening of the error distribution over TLS detuning. 

Importantly, despite spectral broadening, we find that the error cross section based on leading-order error~(\ref{Eq:TLSDeph-loss_g2}) is \textit{precisely} the same as in the Hamiltonian case:
\begin{align}
\sigma_t \equiv \int_{-\infty}^{\infty} d\Delta_{tq}\; E_t = \pi\,g_{qt}^{2}\,\tau_g +O\!\left(g_{qt}^{4}\tau_g^3\right),
\label{Eq:TLSDeph-integral_loss}
\end{align}
which is independent of TLS decoherence rates. The effect of $\gamma_{t\downarrow}$ and $\gamma_{t\phi}$ is therefore to redistribute $E_t$ over detuning, through the overall dephasing rate $\gamma_{t2}$, without changing the cross section.
%%%%%%%%%%%%%%%%%%%%%%%%%%%%%%%%%%%%%%%%%%%%%%%%%%%%%%%%%%%%%%%%%%%%%%%%%%%%%%%%%%%%%%%%%%%%%%%%%%%%%%%%%%%%%

%%%%%%%%%%%%%%%%%%%%%%%%%%%%%%%%%%%%%%%%%%%%%%%%%%%%%%%%%%%%%%%%%%%%%%%%%%%%%%%%%%%%%%%%%%%%%%%%%%%%%%%%%%%%%%%%%%%%%
\section{Connection to randomized benchmarking}
\label{App:CohTLSModel-RB}
Randomized benchmarking (RB) measures the qubits while leaving the TLS unobserved. To connect the TLS-induced gate error to RB, we therefore trace over the TLS and compute the gate error of the reduced channel. In the weak-error regime with gate-independent noise, this error estimates the TLS contribution to the RB error per
Clifford \cite{magesan2011scalable,magesan2012efficient}. In deriving the reduced channel below, we assume that the TLS is effectively in its ground state at the start of each Clifford.

Following Appendix~\ref{App:CohTLSModel}, we derive the single-qubit result explicitly and state the corresponding result for two qubits. After tracing, the qubit channel has two Kraus operators, $\hat{U}_{q|0}$ and $\hat{U}_{q|1}$, corresponding to final TLS states $\ket{0_t}$ and $\ket{1_t}$, respectively, and with $\hat{U}_{q|0}$ given by
Eq.~(\ref{Eq:CohTLSModel-Def of Uq}). From the first column of Eq.~(\ref{Eq:CohTLSModel-SU(2) parameterization}), the transition $\ket{1_q0_t}\to\ket{0_q1_t}$ gives
\begin{align}
\begin{split}
\hat{U}_{q|1}
&= \sqrt{p_{q\leftrightarrow t}}e^{-i\beta_t}\hat{s}_q^- \\
&= \begin{bmatrix}
0 & \sqrt{p_{q\leftrightarrow t}}e^{-i\beta_t}\\
0 & 0
\end{bmatrix} \;,
\end{split}
\label{Eq:CohTLSModel-Def of Uq1}
\end{align}
where $\hat{s}_q^-=\ket{0_q}\bra{1_q}$. Since the final TLS states
are orthogonal, the partial trace sums the two qubit outputs. The
fidelity with the pure ideal output is linear in this sum, so applying
Eq.~(\ref{Eq:CohTLSModel-Def of F_avg}) to each branch gives
\begin{align}
F_{\text{t}}^{\text{red}}
&= F(\hat{U}_{q|0},\hat{U}_i)
 + F(\hat{U}_{q|1},\hat{U}_i) \;.
\label{Eq:CohTLSModel-reduced fidelity}
\end{align}
With $\hat{U}_i=\hat{I}_{2\times 2}$, the matrix in
Eq.~(\ref{Eq:CohTLSModel-Def of Uq1}) has
$\Tr(\hat{U}_{q|1}^{\dag}\hat{U}_i)=0$, while
$\Tr(\hat{U}_{q|1}\hat{U}_{q|1}^{\dag})=p_{q\leftrightarrow t}$.
The second branch thus contributes
\begin{align}
F(\hat{U}_{q|1},\hat{U}_i)
&= \frac{p_{q\leftrightarrow t}}{d(d+1)}
 = \frac{p_{q\leftrightarrow t}}{6} \;, \quad d=2 \;.
\label{Eq:CohTLSModel-excited TLS fidelity}
\end{align}

The first term in Eq.~(\ref{Eq:CohTLSModel-reduced fidelity}) is the projected fidelity in Eq.~(\ref{Eq:CohTLSModel-F_avg Sol}). The reduced-channel error is therefore reduced by $p_{q\leftrightarrow t}/6$ as
\begin{align}
\begin{split}
E_{\text{t}}^{\text{red}}
&\equiv 1-F_{\text{t}}^{\text{red}}
 = E_{\text{t}}-\frac{p_{q\leftrightarrow t}}{6} \\
&= \frac{p_{q\leftrightarrow t}}{3}
 + \frac{p_{q\leftrightarrow t}^2}{24}
 + \frac{\alpha_q^2}{6} + O(g_{qt}^6\tau_g^6) \;.
\end{split}
\label{Eq:CohTLSModel-reduced 1Q error}
\end{align}
For time-dependent detuning the leading term in
Eq.~(\ref{Eq:CohTLSModel-reduced 1Q error}) still uses the swap probability
$p_{q\leftrightarrow t}$, now given by Eq.~(\ref{Eq:CohTLSModel-p_(t<>q)}).
The reduced-error cross section is therefore 
\begin{align}
\sigma_t^{\text{red}} = \frac{2}{3}\pi g_{qt}^2\tau_g \;,
\label{Eq:CohTLSModel-sigma_t^red}
\end{align}
at leading order based on Eq.~(\ref{Eq:CohTLSModel-universal error}).

For a two-qubit gate on $q_a$ and $q_b$, let
$p_{q_a\leftrightarrow t\mid n_b}$ be the probability that $q_a$
transfers an excitation to the TLS while $q_b$ remains in $\ket{n_b}$,
with $n_b=0,1$. Each swap acts on one of four computational inputs and
contributes $p_{q_a\leftrightarrow t\mid n_b}/4$ to the leading
projected error. If the swap is traceless in the ideal-gate frame,
tracing over the TLS adds $p_{q_a\leftrightarrow t\mid n_b}/20$
to the fidelity [Eq.~(\ref{Eq:CohTLSModel-Def of F_avg})], yielding a
reduced error of $p_{q_a\leftrightarrow t\mid n_b}/5$. In the canonical
local-swap approximation, each swap probability integrates to
$2\pi g_{at}^2\tau_g$ [Eq.~(\ref{Eq:CohTLSModel-universal error})],
where $g_{at}$ is the coupling between $q_a$ and the TLS. The resulting
reduced-error cross section is $2\pi g_{at}^2\tau_g/5$ for each state of
$q_b$ and $4\pi g_{at}^2\tau_g/5$ when both contributions are summed.
%%%%%%%%%%%%%%%%%%%%%%%%%%%%%%%%%%%%%%%%%%%%%%%%%%%%%%%%%%%%%%%%%%%%%%%%%%%%%%%%%%%%%%%%%%%%%%%%%%%%%%%%%%%%%%%%%%%%%

\bibliographystyle{unsrt}
\bibliography{tls_bibliography}

\end{document}